%% file: manuscript_08Dec2026.tex
\documentclass[aps,physrev,twocolumn,superscriptaddress,nofootinbib,
  amsmath,amssymb,floatfix,longbibliography]{revtex4-2}

\usepackage{graphicx}
\usepackage{mathtools}
\usepackage{booktabs}
\usepackage{bm}
\usepackage{xcolor}
\usepackage[colorlinks=true,linkcolor=blue!55!black,citecolor=blue!55!black,
            urlcolor=blue!55!black]{hyperref}
\usepackage{ulem}

\newcommand{\ket}[1]{\lvert #1 \rangle}
\newcommand{\bra}[1]{\langle #1 \rvert}
\newcommand{\braket}[2]{\langle #1 \vert #2 \rangle}
\newcommand{\avg}[1]{\langle #1 \rangle}
\newcommand{\Uf}{\hat{U}_F}
\newcommand{\Pex}{\hat{P}}
\newcommand{\Ppos}{\hat{\Pi}_{\mathrm{x}}}
\newcommand{\Pcoin}{\hat{\Pi}_{\mathrm{c}}}
\newcommand{\adag}[1]{\hat{a}^{\dagger}_{#1}}
\newcommand{\aop}[1]{\hat{a}_{#1}}
\newcommand{\nop}[1]{\hat{n}_{#1}}
\newcommand{\Svec}[1]{\hat{\vec{S}}_{#1}}
\newcommand{\Dpar}{\hat{D}_{\parallel}}
\newcommand{\Dperp}{\hat{D}_{\perp}}
\newcommand{\Vcoll}{\hat{V}_{\mathrm{c}}}
\newcommand{\Vex}{\hat{V}_{\mathrm{ex}}}
\newcommand{\Wop}{\hat{W}}
\newcommand{\up}{\uparrow}
\newcommand{\dn}{\downarrow}
\newcommand{\ident}{\mathbb{I}}
\newcommand{\Pb}{P_{\mathrm{b}}}
\newcommand{\Pinf}{P_{\infty}}
\newcommand{\PS}{\hat{P}_{S}}
\newcommand{\Tz}{T_{0}}

\newcommand{\tavdel}[1]{\textcolor{violet}{}}

\begin{document}

\title{Interaction selection rules in two-particle discrete-time quantum walks}

\author{Kanad Sengupta}
\affiliation{Instrumentation and Applied Physics, Indian Institute of Science, India}
\affiliation{Quantum Optics \& Quantum Information Laboratory,
Department of Electronic Systems Engineering, Indian Institute of Science, India}

\author{Anirudh Verma}
\affiliation{Quantum Optics \& Quantum Information Laboratory,
Department of Electronic Systems Engineering, Indian Institute of Science, India}

\author{Trijeet Chandra}
\affiliation{Department of Physics, Indian Institute of Science, India}
\affiliation{Quantum Optics \& Quantum Information Laboratory,
Department of Electronic Systems Engineering, Indian Institute of Science, India}

\author{C. M. Chandrashekar}
\affiliation{Quantum Optics \& Quantum Information Laboratory,
Department of Electronic Systems Engineering, Indian Institute of Science, India}

	\begin{abstract}

Interacting quantum walks provide a powerful framework for simulating the dynamics of interacting quantum particles. Experimentally, two-particle discrete-time quantum walks with interactions have been realized using photons and superconducting qubits. Their interactions, however, are usually parametrized for distinguishable walkers, leaving unclear which interaction channels identical particles can actually sense. We decompose the Floquet step into exchange and relative-parity sectors, verify the resulting selection rules by direct propagation, and analyse pair confinement through the Bloch spectra of the relative motion. Exchange symmetry acts as an internal filter: it reduces a general on-site ($U(4)$) collision operation to a ($U(3)$) block on the triplet for bosons and to a single phase on the singlet for fermions, implying that fermions cannot sense the same-spin collision phase or on-site coin flips. Relative-coordinate parity acts as a spatial filter: the initial separation selects either the contact channel or the strictly nearest-neighbour channel. For walkers initialized on opposite sublattices, bosons and fermions exhibit identical position and coin distributions but momentum correlations shifted by $\pi$. The two filters also distinguish two mechanisms of confinement. The same-spin phase binds only bosonic pairs, and their confinement follows from a rank-two secular equation that agrees with direct propagation to within $10^{-3}$. At the Heisenberg SWAP point, flat bands cage pairs of either statistics, with additional contact binding for bosons. Caging sustains a period-two oscillation of the internal entanglement, whereas binding allows it to relax, so the two mechanisms can be distinguished without spectroscopy. Both filters hold exactly for any number of walkers and provide two null tests, each sensitive to a different kind of experimental imperfection.
	\end{abstract}


\maketitle

\section{Introduction}

Discrete-time quantum walks (DTQWs) turn a simple sequence of coin rotations
and conditional translations into a controllable Floquet dynamics
\cite{aharonov1993,knight2003}. Their optical forerunner was the quantum
Galton board~\cite{bouwmeester1999}, and the construction extends to larger
coin spaces~\cite{inui2005} and  in suitable limits, it  connects to
continuous-time quantum walks and Hamiltonian evolution~\cite{childs2010,schmitz2016}.
The single-particle dynamics has led to physics that includes Dirac limits
\cite{strauch2006,Chandrashekar2010Relationship,Chandrashekar2013TwoComponent,Mallick2016DiracCA,Kumar2018Bounds},
Dirac dynamics in curved space-time~\cite{Mallick2019CurvedSpacetime},
neutrino oscillations~\cite{dimolfetta2016,Mallick2017Neutrino,Sahu2024OpenNeutrino},
synthetic gauge fields~\cite{arnault2016,gauge3dphotonics},
topological phases~\cite{kitagawa2012a,kitagawa2012b}, spatial
search~\cite{roget2020}, and localization by disorder or
defects~\cite{chan2011, chan2012, crespi2013,chen2016}.  The same step sequence has been experimentally implemented using photons~\cite{schreiber2010,schreiber2012,AmeenYasir2023SplitStep},
neutral atoms~\cite{karski2009,genske2013}, trapped
ions~\cite{zahringer2010,huerta2020}, and superconducting
circuits~\cite{flurin2017,ramasesh2017,yan2019,gong2021}.  For two walkers, however, the central question goes beyond how interactions modify the walk. It is also important to determine whether a given interaction
channel is accessible under the chosen particle statistics and initial condition.

We know that exchange statistics already produces
bunching and antibunching without interactions~\cite{omar2006,stefanak2011},
as demonstrated with correlated photons~\cite{peruzzo2010,sansoni2012,berry2011}.
Once an interaction is introduced, the walk can support creation of molecular bound states,
scattering resonances, and confined pairs. The spectral construction of bound molecules and the probability of
preparing them were established~\cite{ahlbrecht2012}. Subsequent work
considered oscillating or repelling pairs~\cite{WANG20161}, long-range couplings~\cite{Alonso-Lobo_2018},
exactly solvable fermionic automata~\cite{bisio2018thirring,bisio2018},
Floquet scattering~\cite{bisio2021}, and disorder
\cite{malishava2020,toikka2020,lahini2010}. In continuous-time lattices,
nearest-neighbour interactions make two-particle co-walking depend on
statistics~\cite{qin2014}, and walks with more than two particles raise
questions of multipartite entanglement~\cite{multipartite} and optimal
spreading~\cite{optimization2024}. Even two walkers on an open line build up
genuine multipartite entanglement close to its maximal value, largely
independently of the initial Bell state and of the coin~\cite{hazra2026}. Interacting walks have been experimentally simulated on a
superconducting processor~\cite{yan2019} and with photons~\cite{zheng2024},
so these questions are now experimentally relevant.

The ingredients of an interacting two-walker step also occur outside engineered
walks. Two flipped spins in a ferromagnetic chain hop, interact through exchange
and form two-magnon bound states~\cite{wortis1963}; such states have been
resolved site by site with atoms in an optical lattice~\cite{fukuhara2013}, as
have repulsively bound atom pairs~\cite{winkler2006}. In a double quantum dot,
two electrons can enter the same dot only in the spin singlet. This Pauli spin
blockade~\cite{ono2002} is the fermionic case of the internal-state filter derived
below, and the exchange pulse that swaps two electron spins~\cite{loss1998,petta2005}
is the SWAP point of our exchange layer. Geminate radical pairs recombine at
contact only from the singlet, and a magnetic field affects the yield only if the
two electron spins precess differently~\cite{steiner1989,hore2016}, which can be modelled as walkers with asymmetric coin operations.
Interference can also confine particles without attraction: in Aharonov--Bohm cages a magnetic flux makes every
band flat~\cite{vidal1998,mukherjee2018}, and an interaction lets pairs escape the
cage~\cite{vidal2000,martinez2023}. A two-particle walk in which exchange symmetry,
spatial parity and the confinement mechanism can be controlled separately is a
common model for all of these situations.

A separate line of work treats interactions at the mean-field level, by
letting the coin depend on the local amplitude of the walker. Such nonlinear
walks were introduced for an optical Galton board~\cite{navarrete2007} and
through feed-forward coins~\cite{shikano2014}. They support solitons and
nonlinear Dirac dynamics~\cite{lee2015,maeda2019,brightdark2024}, obey weak
limit theorems~\cite{maeda2018}, and show self-trapping and chaotic
regimes~\cite{emergent2020,nonlinear3state2022}. In nonlinear photonic
lattices, nonlinearity competes with Anderson
localization~\cite{pikovsky2008,lahini2008}, and nonlinear waveguide chips
generate biphoton states through cascaded walks~\cite{solntsev2014}. A
mean-field coin describes a single effective wave function, but fails to reveal which interaction channels a given exchange sector can reach, that requires the two-particle walk itself.

What has been missing is an organizing principle for this question. Once
exchange symmetry and the walk geometry are imposed, ``the interaction''
splits into parts that behave differently. A local interaction for two
distinguishable two-level walkers is an arbitrary $U(4)$ operation on their
joint coin. Identical particles occupy only an exchange sector of that space.
Independently, the conditional shift preserves the parity of the relative
coordinate, so the initial state can exclude an entire set of interaction distances.
The first restriction acts on internal channels and the second on spatial
channels. Treating them together gives a selection-rule description of the
two-particle walk.

We develop that description and use it to connect interaction structure,
measurements, and spectra. First, at coincidence exchange symmetry reduces the
local coin unitary to $U(3)\oplus U(1)$. Bosons sample the triplet $U(3)$ block,
whereas fermions sample only the singlet phase. This identifies on-site
coin-changing operations and the same-spin collision phase as bosonic
channels, and answers the open coin-flip question posed for general local
interactions~\cite{mittal2026}. Second, conservation of the parity of
$r=x_1-x_2$ separates contact from odd-separation interactions. A strict
nearest-neighbour exchange, for instance, has exactly no effect on a
same-sublattice initial state. Third, the two filters determine what a detector can infer about statistics.
For an exchange-symmetric step, a label-insensitive measurement of a general
distinguishable initial state is an exchange-weighted mixture of the bosonic and
fermionic distributions. Initial states on opposite sublattices obey a stronger, exact
staggered relation between the projected amplitudes. It makes all
position-and-coin probabilities identical while translating one momentum
correlation map by $\pi$. The readout must therefore resolve the two
sublattices to see a difference. This criterion also explains the equality
observed for an odd-separation initial state in the impurity model~\cite{yamagishi2026}, without attributing it to that particular
interaction. Finally, we show that the same selection rules distinguish two forms of
confinement that look similar in real-space plots. Bound pairs of this kind
are familiar from optical lattices, where repulsively bound atom
pairs~\cite{winkler2006} and magnon bound states~\cite{fukuhara2013} have
been observed directly. In the walk, the same-spin phase is a rank-two defect
in each centre-of-mass momentum block and produces purely bosonic bound
branches. At the Heisenberg SWAP point, two exactly flat bands instead
generate kinematic caging; the omitted contact operation then adds binding
mainly in the bosonic sector. Spectral weights and direct propagation confirm
the distinction. The distinction is also visible in the entanglement of the pair: caging freezes
it, with a period-two oscillation that never dephases, while binding lets it
relax internally and grow spatially. It also yields two experimentally different null tests. The
fermionic response to the same-spin phase is protected by exchange symmetry,
and odd-sector position blindness is protected by sublattice parity.

Section~\ref{sec:model} defines the step and the lattice convention. Sections~\ref{sec:structure} and~\ref{sec:parity}
derive the internal and spatial filters, respectively.  Section~\ref{sec:observables} turns them into measurement and correlation
statements. Sec.~\ref{sec:spectrum} resolves the two confinement mechanisms and shows how they entangle the walkers
 and Sec.~\ref{sec:robust} identifies which imperfections break each null. We use second quantization as compact notation
for the exchange constraints~\cite{rohde2011}. Detailed derivations and
numerical checks are collected in the Appendices and Supplemental Material,
Secs.~\ref{supp:fock}--\ref{supp:coin}.

\section{Model and organizing symmetries}
\label{sec:model}

 The model can be structured into three parts, a one-body step that locks each walker to a sublattice, interactions resolved by separation, and an
exchange-symmetric two-particle evolution. We define them here before applying
the two filters. The order of the interaction layers in Eq.~\eqref{eq:step} is
kept fixed throughout, so every comparison changes a parameter or a statistics
sector rather than the Floquet protocol itself.

\subsection{Walk step and notation}

Modes are labelled $m=(x,s)$, with $x\in\mathbb{Z}$ a lattice site and
$s\in\{\up,\dn\}$ the coin. Creation operators obey
$[\aop{x,s},\adag{y,t}]_{\mp}=\delta_{xy}\delta_{st}$, with the commutator for
bosons and the anticommutator for fermions; distinguishable walkers are two
mutually commuting species. We use $\nop{x,s}=\adag{x,s}\aop{x,s}$,
$\nop{x}=\sum_s\nop{x,s}$ and
$\Svec{x}=\tfrac12\sum_{s,t}\adag{x,s}\vec\sigma_{st}\aop{x,t}$. The single-particle step is $u=S(\ident\otimes C)$, with the conditional shift
$S$ taking $\ket{\up} \mapsto \ket{x+1}$ and $\ket{\dn}\mapsto \ket{x-1}$ and the coin
\begin{equation}
C(\vartheta)=\begin{pmatrix}\cos\vartheta&\sin\vartheta\\
\sin\vartheta&-\cos\vartheta\end{pmatrix},
\label{eq:coin}
\end{equation}
which is the Hadamard coin at $\vartheta=\pi/4$. We use the Hadamard coin as a
maximally mixing reference throughout unless stated otherwise; the exact
selection rules do not depend on this choice, and Sec.~\ref{sec:structure}
checks two additional angles. The single-particle step is lifted to
many particles by the operator $\Gamma(u)$, defined by
\begin{equation}
\Gamma(u)\,\adag{m}\,\Gamma(u)^{\dagger}=\sum_n u_{nm}\,\adag{n},
\qquad \Gamma(u)\ket{0}=\ket{0},
\label{eq:gamma}
\end{equation}
so that $\Gamma(u)$ acts as $u$ on one-particle states and as $u\otimes u$ on
two-particle states. With $\hat b^{\dagger}_m=\sum_n u_{nm}\adag{n}$ one
finds
\begin{equation}
\big[\hat b_m,\hat b^{\dagger}_n\big]_{\mp}
=\sum_{k,l}u^{*}_{km}u_{ln}\big[\aop{k},\adag{l}\big]_{\mp}
=\big(u^{\dagger}u\big)_{mn},
\label{eq:isometry}
\end{equation}
so the transformed operators keep their commutation relations if and only if
$u$ is an isometry. The conditional shift is bijective, so here $u$ is
unitary.

\subsection{Interaction channels}

One time step is
\begin{equation}
\Uf=\Wop\,\Vex\,\Vcoll\,\Gamma(u),
\qquad \ket{\Psi(t)}=\Uf^{\,t}\ket{\Psi(0)} .
\label{eq:step}
\end{equation}
All spectral results below come from diagonalizing $\Uf$ itself; we use no
high-frequency expansion. The layers are normal-ordered functions of density
and spin operators and therefore conserve particle number.

The collision phase generalizes Ref.~\cite{mittal2026},
\begin{gather}
\Vcoll=e^{\,i\theta_+\Dpar+i\theta_-\Dperp},\label{eq:vcoll}\\
\Dpar=\sum_{x,s}\tfrac12\nop{x,s}(\nop{x,s}-1),\qquad
\Dperp=\sum_x\nop{x,\up}\nop{x,\dn},\nonumber
\end{gather}
where $\Dpar$ counts pairs on the same site with equal coins and $\Dperp$
pairs on the same site with opposite coins. The Heisenberg exchange,
\begin{equation}
\Vex=\exp\Big[-2i\sum_{x\neq y}\phi_{|x-y|}\,\Svec{x}\!\cdot\!\Svec{y}\Big],
\qquad\phi_r=\phi\,|r|^{-\alpha},
\label{eq:vex}
\end{equation}
reduces for two particles to $e^{-i\phi_r\vec\sigma_1\cdot\vec\sigma_2}
=e^{-i\phi_r}[\ident+(e^{4i\phi_r}-1)\PS]$, with $\PS$ the singlet projector
(Appendix~\ref{app:vex}); at $\phi_r=\pi/4$ it equals
$e^{-i\pi/4}\,\mathrm{SWAP}$. It acts only when the walkers are on different
sites, so it lies outside the local family~\cite{mittal2026}. A
power-law tail is natural for trapped ions, where $0\leq\alpha\leq3$ is
tunable~\cite{britton2012,jurcevic2014,richerme2014}, for Rydberg atoms with
$\alpha=3$ or $6$~\cite{browaeys2020}, and for polar molecules with
$\alpha=3$~\cite{yan2013}. Superexchange~\cite{duan2003,trotzky2008} decays
exponentially and is effectively nearest-neighbour, so it cannot supply such a tail. The extended Hubbard layer, with $U$ on-site and $V$
nearest-neighbour, is
\begin{equation}
\Wop=\exp\Big[-i\tau\Big(\tfrac U2\sum_x\nop{x}(\nop{x}-1)
+V\sum_x\nop{x}\nop{x+1}\Big)\Big];
\label{eq:hubbard}
\end{equation}
only $\tau U$ and $\tau V$ enter, and we set $\tau=1$.

\begin{figure*}[t]
\centering
\includegraphics[width=\textwidth]{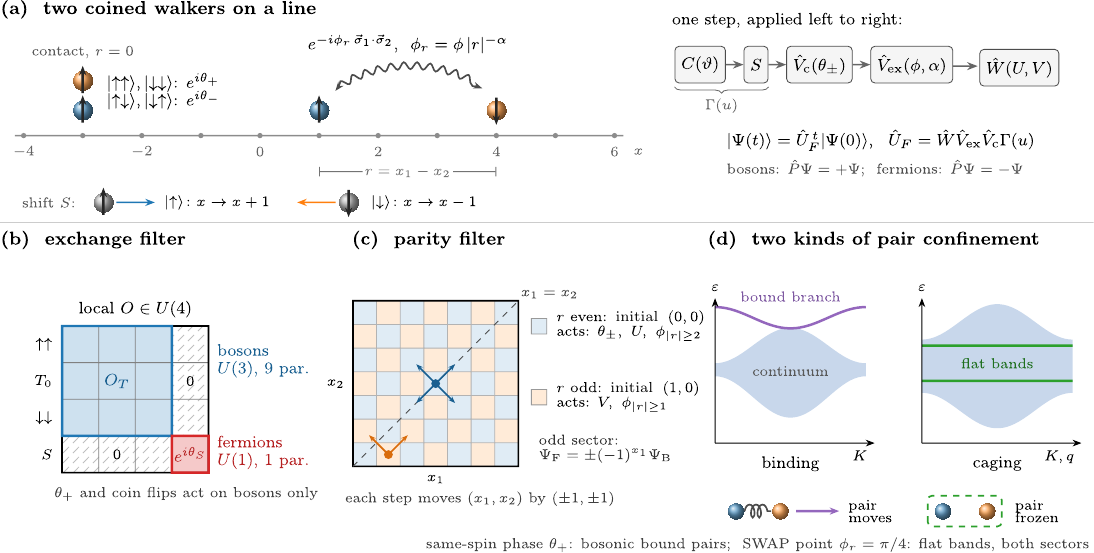}
\caption{\textbf{Schematic of the model and the underlying physical mechanisms.} (a)~Two walkers with a two-level coin
(arrows) on a line. One Floquet step applies the coin $C(\vartheta)$ and the
conditional shift $S$ to each walker, then a contact phase $\theta_+$
($\theta_-$) to walkers on the same site with equal (opposite) coins, a
Heisenberg exchange of strength $\phi_r=\phi|r|^{-\alpha}$ between walkers a
distance $r$ apart, and extended Hubbard phases $U$ and $V$. (b)~Exchange filter.
At contact a local coin operation $O\in U(4)$ splits into a triplet block
$O_T\in U(3)$, which only bosons see, and a singlet phase $e^{i\theta_S}$, which
only fermions see. (c)~Parity filter. Each step moves $(x_1,x_2)$ by
$(\pm1,\pm1)$, so the parity of $r=x_1-x_2$ is conserved: an initial state at $r=0$
explores even separations, where the contact couplings act, and one at
$r=1$ explores odd separations, where the nearest-neighbour couplings act and
$\Psi_{\mathrm F}=\pm(-1)^{x_1}\Psi_{\mathrm B}$. (d)~Two ways to confine the
pair. The same-spin phase produces dispersive bound branches outside the
two-particle continuum (binding: the pair moves as a unit). At the SWAP point
$\phi_r=\pi/4$ two exactly flat bands appear (caging: the pair does not move).}
\label{fig:cartoon}
\end{figure*}

Panel~(a) in Fig.~\ref{fig:cartoon} schematic of the model model defined above. It shows
 one Floquet step, Eq.~\eqref{eq:step}: the coin of Eq.~\eqref{eq:coin}
and the conditional shift act on each walker, followed by the collision
phase, Eq.~\eqref{eq:vcoll}, the Heisenberg exchange, Eq.~\eqref{eq:vex}, and
the extended Hubbard layer, Eq.~\eqref{eq:hubbard}. 
In the same figure, panels~(b) and~(c) illustrates the internal and spatial selection rules derived in
Secs.~\ref{sec:structure} and~\ref{sec:parity}, and panel~(d) the two
confinement mechanisms analysed in Sec.~\ref{sec:spectrum}.

\subsection{Exchange sectors and benchmark initial states}
\label{sec:launches}

For two particles we write the state as $\Psi_{s_1s_2}(x_1,x_2)$. The
exchange operator $\Pex=\Pcoin\Ppos$ swaps coins and positions together, and
$\Pcoin$ and $\Ppos$ commute. Every layer of Eq.~\eqref{eq:step} commutes with
$\Pex$. The bosonic ($\Pex=+1$) and fermionic ($\Pex=-1$) sectors therefore
never mix, and the statistics is fixed by the initial state
alone. We check this reduction against an explicit Fock-space construction
(Appendix~\ref{app:num}).

To compare statistics we use one initial state throughout the even sector,
$\ket{\up\dn}\ket{0,0}$. Its bosonic and fermionic projections are the coin
triplet state $\ket{\Tz}=(\ket{\up\dn}+\ket{\dn\up})/\sqrt2$ and the singlet
$\ket{S}$ at the origin, and the unprojected state has equal weight in the
two sectors. This single initial state therefore compares complementary exchange
blocks without changing the spatial wave packet. In the odd sector we use
$\ket{\chi\chi}\ket{1,0}$ with
$\ket{\chi}=(\ket{\up}+i\ket{\dn})/\sqrt2$. The product $\ket{\chi\chi}\ket{0,0}$
~\cite{mittal2026} is already exchange symmetric and appears only where
we benchmark against that work.

\subsection{Physical meaning of the sublattices}
\label{sec:lattice}

The shift moves every walker by exactly $\pm1$ in the model coordinate $x$.
Whether both parities of $x_1-x_2$ correspond to physical configurations
depends on the implementation, and the parity results reported in 
Sec.~\ref{sec:parity} must be read with this in mind. In a two-dimensional
photonic simulation of two walkers~\cite{schreiber2012}, $x_1$ and $x_2$ are
independent coordinates, both parity sectors are physical, and the
interaction layers are coin operations conditioned on $(x_1,x_2)$. The atomic
scheme  is different~\cite{karski2009,genske2013}. There a single step
separates the two spin components of an atom by one physical lattice constant,
so each walker moves by half a lattice constant per step. All physical sites
then belong to a single sublattice at each time, only the even sector exists,
and the physical nearest neighbour sits at $|x_1-x_2|=2$. Each implementation
should be checked against this distinction. We state all results in model
coordinates and treat the photonic encoding as the primary realization of the
odd sector.

\section{Exchange symmetry as an internal-state filter}
\label{sec:structure}

We first hold the spatial condition fixed---the walkers are on the same
site---and ask which internal operations remain physical. The answer is a
block-selection rule, not a small correction to a distinguishable-particle
model: bosons and fermions access complementary blocks of the local coin
unitary. This is the first link in the paper's causal chain and will later
determine which bound states each statistics sector can support.

\subsection{Exchange reduction of the local coin unitary}

Consider the most general local interaction~\cite{mittal2026}: a
unitary $O$ on the joint coin space that is applied when the walkers sit on
the same site, $\hat V=\ident+(O-\ident)\otimes\hat\Pi_0$. Distinguishable
walkers feel all of $O$, which can be any element of $U(4)$. Identical walkers
feel much less, and the reason is physical. When the two walkers share a site,
exchanging the particles only exchanges their coins, because $\Ppos$ acts as
the identity there and $\Pex=\Pcoin$. An interaction between identical
particles cannot tell them apart, so it must commute with $\Pex$, and on the
coincident subspace this means $[O,\Pcoin]=0$. The coin swap has two
eigenspaces, the three symmetric triplet states (eigenvalue $+1$) and the
antisymmetric singlet (eigenvalue $-1$), and $O$ cannot mix them:
\begin{equation}
O=O_T\oplus e^{i\theta_S},
\label{eq:blocks}
\end{equation}
where $O_T$ is a $3\times3$ unitary on the triplet and $e^{i\theta_S}$ a phase
on the singlet.

The statistics then decides which block the walkers see. Two bosons on the
same site must have a symmetric coin state, so they are always in the triplet
and feel only $O_T$, which can be any element of $U(3)$. Two fermions on the
same site must have an antisymmetric coin state, so they are always in the
singlet and feel only the phase $e^{i\theta_S}$. The sixteen real parameters
available to distinguishable walkers shrink to nine for bosons and to one for
fermions. Choosing an exchange-symmetric logarithm, $O=e^{iH}$ with
$H=\sum_{ij}h_{ij}\sigma_i\otimes\sigma_j$, exchange symmetry requires
$h_{ij}=h_{ji}$, and the fermionic phase is
$\theta_S=h_{00}-h_{11}-h_{22}-h_{33}$. The ten real numbers $h_{ij}=h_{ji}$
are exactly the nine parameters of $O_T$ plus the one of $\theta_S$. The
derivation is given in Supplemental Sec.~\ref{supp:blocks}.

\subsection{Surviving Interaction Parameters}

Equation~\eqref{eq:blocks} becomes operational when applied to standard
interaction layers. It yields three consequences that recur in the dynamics
and spectra below.

First, on-site interactions that flip the coins, such as
$\ket{\up\up}\leftrightarrow\ket{\dn\dn}$ or
$\ket{\up\up}\leftrightarrow\ket{\Tz}$, connect triplet states to triplet
states. They live entirely in the triplet block, so they act on bosons and
are invisible to fermions. Second, consider the collision phase $O(\theta_+,\theta_-)$ of
Eq.~\eqref{eq:vcoll}. On the triplet states $(\up\up,\Tz,\dn\dn)$ it acts as
$\mathrm{diag}(e^{i\theta_+},e^{i\theta_-},e^{i\theta_+})$, and on the singlet
it gives $\theta_S=\theta_-$ (Supplemental Sec.~\ref{supp:layers}). The
same-spin phase $\theta_+$ therefore does
nothing to fermions. This is the Pauli principle: two fermions with the same
spin cannot occupy the same site, so $\nop{x,s}\in\{0,1\}$ and the operator
$\Dpar$ vanishes identically. The model with the single parameter $\theta_+$
is the one studied most often, and it is the channel analysed in greatest
detail in Ref.~\cite{mittal2026}. Our result means that it is a two-boson
model whatever statistics was intended. Fermionic lattice models built on
$e^{i\chi\nop{x,\up}\nop{x,\dn}}$, such as the Thirring
automaton~\cite{bisio2018thirring}, contain only $\theta_-$ from the outset. Third, an on-site Heisenberg coupling
$e^{-i\phi\vec\sigma_1\cdot\vec\sigma_2}$ adds nothing new. The operator
$\vec\sigma_1\!\cdot\!\vec\sigma_2$ equals $+1$ on the triplet and $-3$ on
the singlet. For bosons the coupling is the pure phase $e^{-i\phi}$, which is
equivalent to an on-site Hubbard term. For fermions it is the phase
$e^{3i\phi}$, which is equivalent to $\theta_-$.

\subsection{Dynamical validation of the block rule}

The block reduction is exact and does not use the form of the coin. We first
check this independence for $\vartheta=\pi/6$ and $5\pi/12$:
the fermionic response to $\theta_+$ vanishes to machine precision, while
the bosonic response reaches $0.086$ and $0.196$, respectively.

\begin{figure*}[t]
\centering
\includegraphics[width=\textwidth]{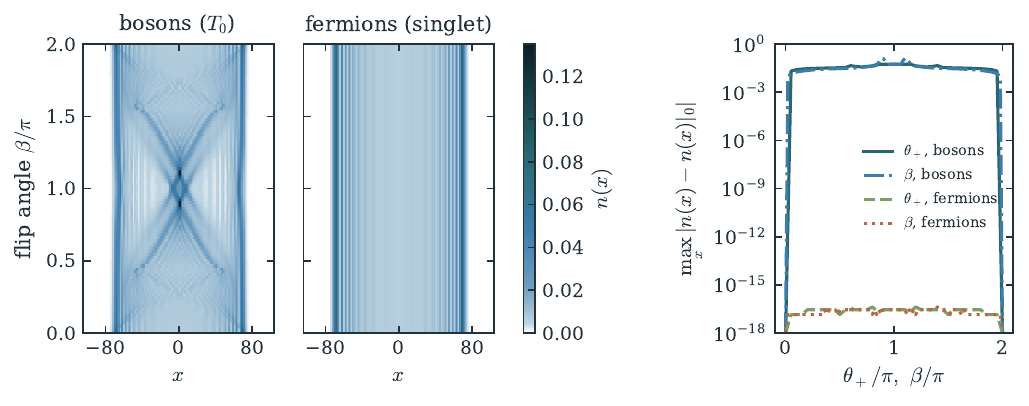}
\caption{\textbf{Exchange filter in the dynamics.} The block structure of Eq.~\eqref{eq:blocks} seen in the dynamics.
Left and centre: marginal density $n(x;t=100)$ against the angle $\beta$ of
an on-site coin flip $\ket{\up\up}\leftrightarrow\ket{\dn\dn}$, for the $\Tz$
and singlet projections of $\ket{\up\dn}\ket{0,0}$. Right: maximal change of
$n(x)$ from its value at zero angle, for the flip and for the same-spin
collision phase $\theta_+$. Both interactions live in the triplet block; the
fermionic curves stay at the floor of double precision over the full period.}
\label{fig:structure}
\end{figure*}

Figure~\ref{fig:structure} then tests whether the predicted inactive block
remains invisible after a full interacting evolution. We draw
random exchange-symmetric $O$ and modify one block at a time. Replacing the
triplet block by the identity leaves the fermionic evolution unchanged to
machine precision. Changing the singlet phase leaves the bosonic evolution
unchanged, also to machine precision. The unprojected initial state, which contains both
sectors, responds to changes of the triplet and singlet blocks by $0.0183$
and $0.00190$, respectively. A coin flip
$\ket{\up\up}\leftrightarrow\ket{\dn\dn}$ of angle $\beta$ moves the bosonic
marginal density by up to $0.129$, whereas the fermionic one is
unchanged to machine precision.

\subsection{Independent parameter content}

The expansion
$\tfrac12\nop{x}(\nop{x}-1)=\Dpar(x)+\Dperp(x)$ shows that the on-site Hubbard
term shifts both collision phases by $-\tau U$, so $U$ is redundant wherever
$\theta_\pm$ act. Of the remaining continuous parameters, four act in the even
sector, $(\theta_+,\theta_-,\phi,\alpha)$, and three in the odd sector,
$(V,\phi,\alpha)$ (Sec.~\ref{sec:parity}). Two discrete relations reduce the
range of parameters that needs to be explored, without removing a parameter.
The first holds at $\alpha=0$: a shift $\phi\to\phi+\pi/2$ multiplies every
off-site block by $-i$, and this is undone, up to a global phase, by
$\theta_\pm\to\theta_\pm-\pi/2$. The second comes from the fact that $C$, $S$
and $\vec\sigma_1\!\cdot\!\vec\sigma_2$ are real. Complex conjugation maps
the evolution at $(\theta_\pm,\phi,\tau)$ from $\Psi_0$ onto the evolution at
$(-\theta_\pm,-\phi,-\tau)$ from $\Psi_0^*$. For a real initial state, observables
are symmetric under $\theta\to2\pi-\theta$ only when the other phases vanish or
are reversed together. Both relations are derived in Supplemental
Sec.~\ref{supp:sym}. The internal-state filter therefore reduces both the
physical parameter space and the numerical search space. It does not yet say
whether the walkers reach the separation at which a surviving parameter acts;
that is the independent spatial filter considered next.

\section{Relative-coordinate parity as a spatial filter}
\label{sec:parity}

Exchange symmetry decides which coin block is available at a given
separation. The conditional shift imposes a second selection rule by deciding
which separations are reachable at all. Because this rule is fixed by the
initial state, it can make a formally present interaction identically inactive.

\subsection{Even and odd separations are invariant sectors}
\label{sec:selection}

The spatial selection rule follows directly from the shift. Each walker moves
by exactly $\pm1$ per step, so
$x_j(t)\equiv x_j(0)+t\pmod 2$, and the relative coordinate $r=x_1-x_2$
changes by $0$ or $\pm2$. The parity of $r$ is conserved. The dynamics splits
into an even sector, reached when the walkers start on the same site, and an
odd sector, reached when they start on adjacent sites. The observation that
walkers starting at odd distance never meet goes back to the meeting problem
~\cite{stefanak2006}. For interactions it means that couplings at even
separations and couplings at odd separations never act in the same walk. In
the even sector only $\theta_\pm$, $U$ and $\phi_{|r|\geq2}$ act; in the odd
sector only $V$ and $\phi_{|r|\geq1}$. In the atomic convention of
Sec.~\ref{sec:lattice} the physical nearest neighbour is $|r|=2$, which lies
in the even sector and is fully active.

\begin{figure*}[t]
\centering
\includegraphics[width=\textwidth]{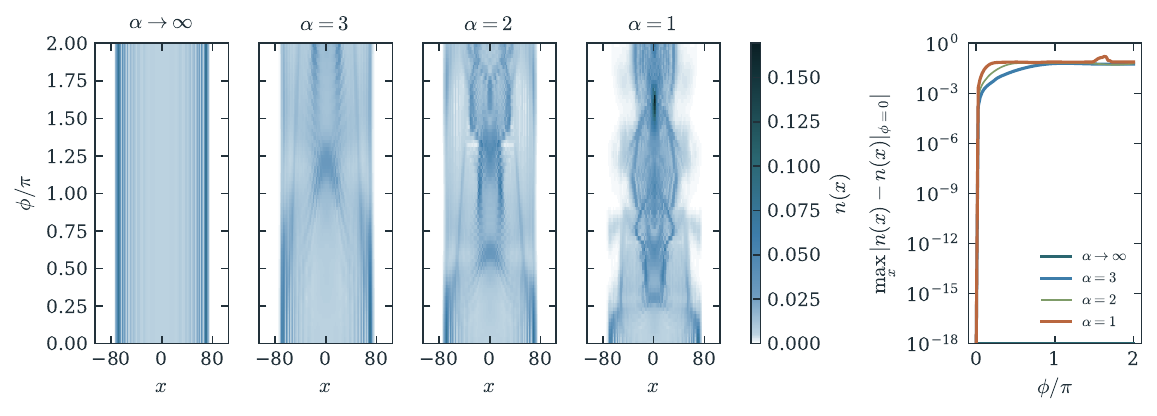}
\caption{\textbf{Parity filter for a nearest-neighbour exchange.} Marginal density $n(x;t=100)$ against the exchange amplitude $\phi$
in the even sector (singlet initial state), for four range exponents. For
$\alpha\to\infty$ the exchange acts only at $|r|=1$ and the map does not
depend on $\phi$ at all (Sec.~\ref{sec:selection}). Right: the drift from
$\phi=0$, at the floor of double precision for $\alpha\to\infty$.}
\label{fig:alpha}
\end{figure*}

A strictly nearest-neighbour exchange makes this clear. As
$\alpha\to\infty$, the coupling $\phi_r=\phi|r|^{-\alpha}$ keeps only
$\phi_1=\phi$, so $\Vex$ acts only at $|r|=1$. Walkers in the even sector are
never at that separation, and the exchange does nothing to them for any value
of $\phi$. The simulation confirms it: the output is bitwise identical to the
free walk for every $\phi$ tested (Fig.~\ref{fig:alpha}). With a longer range
the exchange does act: $\alpha=3$, $2$ and $1$ produce drifts of
$6.36\times10^{-2}$, $6.65\times10^{-2}$ and $0.163$, and the same
nearest-neighbour coupling produces a $9.28\times10^{-2}$ drift in the odd
sector. Any effect of the exchange in the even sector is therefore carried by its tail
(see Supplemental Sec.~\ref{supp:parity} for the counting of active
couplings in each sector).

This exact zero is the spatial counterpart of the fermionic $\theta_+$ null:
the former says that the walkers never visit the interacting separation,
whereas the latter says that they visit it in a coin state on which the
operator vanishes. Keeping the mechanisms separate is essential when the
zeros are used as diagnostics.

\section{Observable consequences of the two filters}
\label{sec:observables}

The two selection rules now determine how particle statistics enters a
measurement. We establish three levels of consequence. First, an unresolved
particle label converts a general initial state into a weighted sum of exchange
sectors. Second, in the odd spatial sector even that distinction disappears
from position probabilities and survives only as a momentum translation.
Third, the same amplitude identity constrains natural occupations and
correlation measures.

\subsection{Label-insensitive detection gives an exchange-weighted mixture}
\label{sec:weights}

Any normalized initial state $\ket{\Psi_{\rm D}}$ of two distinguishable walkers can
be split into a symmetric and an antisymmetric part,
$\ket{\Psi_{\rm D}}=\sqrt{w_+}\ket{\Psi_{\rm B}}+\sqrt{w_-}\ket{\Psi_{\rm F}}$,
with weights $w_\pm=\tfrac12(1\pm\avg{\Pex}_{\rm D})$ and normalized
projections $\ket{\Psi_{\rm B,F}}$. Suppose the detector cannot label the
walkers, so that it records
$\bar P_{\rm D}=\tfrac12[P_{\rm D}(x_1,x_2)+P_{\rm D}(x_2,x_1)]$. We find that
at all times this distribution is the weighted sum of the bosonic and
fermionic ones,
\begin{equation}
\bar P_{\rm D}(x_1,x_2)=w_+P_{\rm B}(x_1,x_2)+w_-P_{\rm F}(x_1,x_2).
\label{eq:weights}
\end{equation}
The reason is that the step commutes with $\Pex$, so the two parts evolve
independently. With $a_{\rm B,F}=\bra{n_1n_2}\Uf^{t}\ket{\Psi_{\rm B,F}}$,
the amplitude for the outcome $(n_1,n_2)$ is
$\sqrt{w_+}a_{\rm B}+\sqrt{w_-}a_{\rm F}$, and the amplitude for the exchanged
outcome is the same with the sign of $a_{\rm F}$ reversed. When the two
probabilities are added, the interference term between the bosonic and
fermionic parts cancels (Supplemental Sec.~\ref{supp:weights}).

For a product initial state $\ket{a}\ket{b}$ one has
$\avg{\Pex}=|\braket{a}{b}|^2\in[0,1]$, so distinguishable walkers in a
product state cover only $w_+\geq\tfrac12$, with equality for orthogonal
single-particle states. The superposition
$\ket{IJ}+e^{i\varphi}\ket{JI}$ reaches every weight,
$w_+=\cos^2(\varphi/2)$; this is the photonic simulation of intermediate
statistics~\cite{matthews2013}. By Eq.~\eqref{eq:weights} it always
produces an incoherent mixture of the two symmetric distributions. True
one-dimensional anyons instead show spatially asymmetric transport once
interactions act~\cite{kwan2024}, so we do not call this mixture anyonic. We
verify Eq.~\eqref{eq:weights} to machine precision with every interaction
switched on. As a control, applying the equal-weight average to the symmetric
initial state $\ket{\chi\chi}\ket{0,0}$, which has $w_-=0$, would be wrong by
$1.1\times10^{-2}$.

Equation~\eqref{eq:weights} also gives the $\theta_+$ null test a practical
use. Only the bosonic part responds to $\theta_+$, so the response of an initial state
is linear in $w_+$, and sweeping $\theta_+$ measures the symmetric fraction of
an encoded pair. In a photonic encoding this certifies the singlet fidelity of
the input (Sec.~\ref{sec:robust}).

\subsection{Odd-sector statistics is shifted rather than absent}
\label{sec:stagger}

The odd spatial sector admits a stronger statement than the mixture rule. For
an exchange-compatible walk, the bosonic and fermionic wave functions are the
same up to a sign that alternates from site to site. Take any initial state
$\ket{d}$ with $x_1(0)-x_2(0)$ odd, and let $\Psi_{\rm B,F}(t)$ be the
evolutions of its normalized projections $(\ident\pm\Pex)\ket{d}$. Then, for
any linear step whose spatial motion is solely the $\pm1$ conditional shift,
\begin{equation}
\Psi_{\rm F}(x_1,x_2;t)=\pm(-1)^{x_1}\,\Psi_{\rm B}(x_1,x_2;t).
\label{eq:stagger}
\end{equation}
The origin of this relation is sublattice locking. Walker~1 starts on one
sublattice in $\ket{d}$ and on the other in the exchanged state
$\Pex\ket{d}$. Since every step moves a walker by exactly one site, the
evolved $\ket{d}$ has walker~1 on sites $x_1\equiv x_1(0)+t$ and the evolved
$\Pex\ket{d}$ on sites $x_1\equiv x_2(0)+t$, which have opposite parities. The
two terms never overlap. Multiplying by $(-1)^{x_1}$ gives them opposite
signs and turns the symmetric combination into the antisymmetric one,
$(-1)^{x_1}\Uf^t(\ident+\Pex)\ket{d}=\pm\Uf^t(\ident-\Pex)\ket{d}$. Because
the two terms do not overlap, $\avg{\Pex}_d=0$ and both projections have the
same norm. The sign in Eq.~\eqref{eq:stagger} is $(-1)^{x_1(0)+t}$; the
full derivation is in Supplemental Sec.~\ref{supp:stagger}.

The algebraic derivation uses neither the exchange symmetry of the step nor the
form of the coin or interactions; it compares the evolutions of the two
projected initial states under any linear, sublattice-preserving step. Their
interpretation as physical bosonic and fermionic sectors additionally assumes
an exchange-compatible step. The identity has three measurement consequences.

The first is that position and coin measurements are blind to the statistics.
Every observable that is diagonal in positions and coins is identical for
bosons and fermions, and by Eq.~\eqref{eq:weights} for every mixture $w_\pm$.

The second is that the statistics appears in momentum space as a rigid shift.
Multiplying by $(-1)^{x_1}$ shifts $k_1$ by $\pi$, so the momentum
correlations obey
\begin{equation}
\Gamma_{\rm B}(k_1+\pi,k_2)=\Gamma_{\rm F}(k_1,k_2)
\label{eq:kshift}
\end{equation}
exactly. Fermions in this sector are not excluded from bunching; they bunch
on the shifted diagonal $k_1=k_2+\pi$.

\begin{figure*}[t]
\centering
\includegraphics[width=\textwidth]{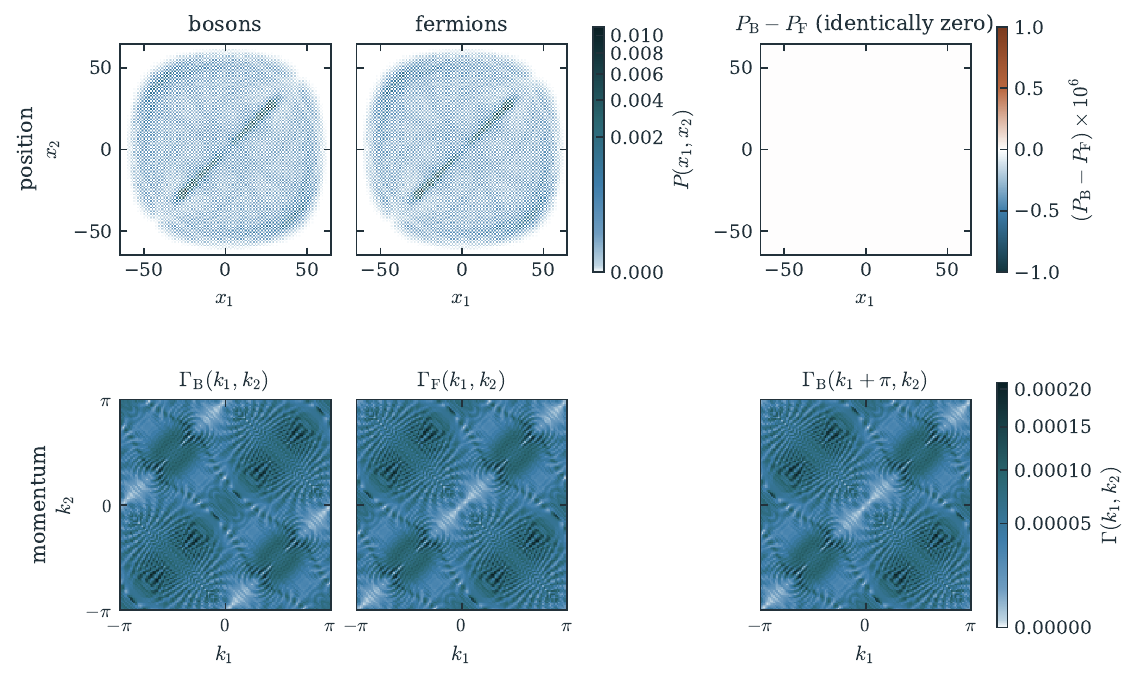}
\caption{\textbf{Odd-sector bosons and fermions differ only in momentum.} Odd-sector initial state $\ket{\chi\chi}\ket{1,0}$ at $t=60$, with $V=1$ and
uniform exchange $\phi=\pi/8$. Top: bosonic and fermionic joint
distributions and their difference, which vanishes identically. Bottom:
momentum correlations. The fermionic map is the bosonic one translated by
$\pi$ along $k_1$, Eq.~\eqref{eq:kshift}. Colour scales are shared within
each row and non-linear (power norm with $\gamma=0.35$ for positions and
$\gamma=0.6$ for momenta).}
\label{fig:stagger}
\end{figure*}

The third concerns the readout. A measurement sees the difference only if it
resolves $k$ modulo $2\pi$, that is, if it resolves the two sublattices. A
readout that folds the Brillouin zone by $\pi$ is blind again, and so is any
implementation in which $k$ and $k+\pi$ label the same physical quasi-momentum
(Sec.~\ref{sec:lattice}). It was observed in Ref.~\cite{camacho2025} that
statistics becomes irrelevant when two walkers share no spatial modes; Eq.~\eqref{eq:stagger} makes this exact and shows
where the information goes. Figure~\ref{fig:stagger} checks both relations to
machine precision with a nearest-neighbour phase and uniform exchange active.
As a control, the unshifted momentum distributions differ by
$1.6\times10^{-4}$, comparable to the largest momentum-space signal
$2.09\times10^{-4}$.

The relation also explains an observation made in a different model.
Reference~\cite{yamagishi2026} considered two delta-function walkers initialized
at separation $x_0=21$ and coupled only through a magnetic impurity. There,
the fermionic and bosonic distributions coincide exactly while the wave
functions differ by a phase of $\pi$, and this was attributed to the indirect
character of the interaction. The shift in that model is
the $\pm1$ shift used here, and $x_0=21$ is odd, so the equality follows from
Eq.~\eqref{eq:stagger} alone and would hold for any position-diagonal
interaction. The same study also
found that the statistics do differ when one walker is initialized in a bound
eigenstate. Such an initial state necessarily occupies both sublattices, because an
eigenstate of a step that exchanges the sublattices must have weight on each,
and the sublattice locking is lost. In a toy impurity model of the same
symmetry class we find exact equality at $x_0=21$ and a difference of
$8\times10^{-3}$ at $x_0=20$.

\subsection{Consequences for one-body correlations}
\label{sec:entanglement}

Correlations between identical particles have to be measured against the
right uncorrelated reference. Let $n_i$ be the natural occupations of the
one-body density matrix~\cite{peschel2003}, normalized to $\sum_i n_i=2$. The one-body entropy
$\mathcal E_{\rm vN}=-\sum_i(n_i/2)\log_2(n_i/2)$ equals one bit for a single
Slater determinant, even though such a state has no correlations beyond
antisymmetry. For fermions we therefore use the Slater entropy
$\mathcal E_{\rm S}=-\tfrac12\sum_in_i\log_2n_i=\mathcal E_{\rm vN}-1$, which
vanishes exactly for a Slater
determinant~\cite{schliemann2001,eckert2002,plastino2009}. For bosons the
baseline depends on the reference: it is zero for a condensate and one bit
for a permanent of two orbitals. The $\Tz$ projection of
$\ket{\up\dn}\ket{0,0}$ is such a permanent, and we report
$\mathcal E_{\rm vN}-1$. This subtraction is fixed by the initial state, not by the
evolved state, and it would turn negative if the pair evolved towards a
single orbital; that does not happen in the scans below. We also use the
spatial mode entropy $\mathcal E_{\rm mode}$ for the cut at $x=0$. Because
the total particle number is fixed, the reduced state of the left half is
block diagonal in the number of particles it contains, and it follows
directly from the two-particle amplitudes.

\begin{figure*}[t]
\centering
\includegraphics[width=\textwidth]{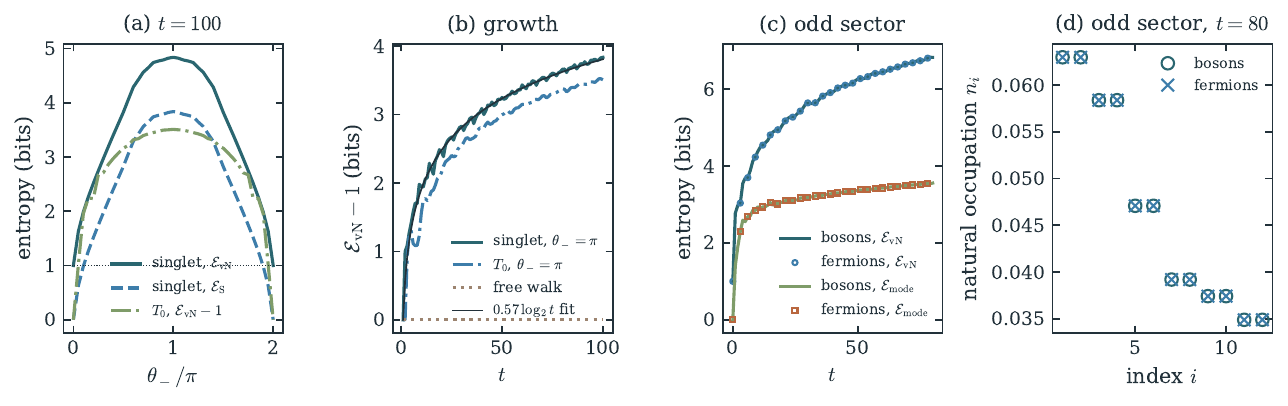}
\caption{\textbf{One-body correlations of bosonic and fermionic pairs.} (a) Entropies at $t=100$ against $\theta_-$
for the singlet and $\Tz$ projections of $\ket{\up\dn}\ket{0,0}$; the dotted
line marks the one-bit antisymmetrization baseline. (b) Growth in time at
$\theta_-=\pi$, with the free walk and a logarithmic fit. (c) Odd sector,
initial state $\ket{\chi\chi}\ket{1,0}$ with $V=1$ and $\phi=\pi/8$: one-body and
mode entropies of bosons (lines) and fermions (symbols) coincide at every
time. (d) The twelve largest natural occupations at $t=80$; the bosonic ones
pair up exactly as the fermionic ones do.}
\label{fig:entangle}
\end{figure*}

Figure~\ref{fig:entangle}(a) shows the entropies at $t=100$ against the
opposite-spin phase $\theta_-$, the only on-site channel fermions have. The
two singlet curves are separated by exactly one bit (to machine precision).
The Slater entropy of the free walk vanishes to machine precision, since $\Gamma(u)$
maps Slater determinants to Slater determinants. Both curves are mirror
symmetric about $\theta_-=\pi$ to machine precision because the singlet initial state is
real (Sec.~\ref{sec:structure}). The Slater entropy grows logarithmically,
$\mathcal E_{\rm S}\simeq0.573\log_2t$ at $\theta_-=\pi$
[Fig.~\ref{fig:entangle}(b)]. The bosonic pair from the same initial state follows a
different curve, as it must in the even sector.

In the odd sector Eq.~\eqref{eq:stagger} settles the question without any
computation. The staggered sign $(-1)^{x_1}$ is a unitary that acts on
walker~1 alone. The one-body density matrices of the two statistics are
therefore unitarily equivalent, and every entanglement measure that is
invariant under walker-local unitaries takes the same value for both: the
one-body entropy and spectrum, the walker-walker entropy and the negativity.
The mode entropy coincides as well, because the staggered sign is diagonal in
the modes of each half. The bosonic and fermionic curves are indeed identical
at every time [Fig.~\ref{fig:entangle}(c)]. The one-body spectrum shows this
most clearly. Fermionic natural occupations come in degenerate pairs, a
consequence of the antisymmetry of the amplitude
matrix~\cite{schliemann2001}. In the odd sector the bosonic occupations
inherit the same pairing, to machine precision [Fig.~\ref{fig:entangle}(d)]. Bosons
initialized on opposite sublattices therefore have a fermion-like one-body
spectrum, and their baseline-subtracted entropy equals the fermionic Slater
entropy, so it cannot become negative there. These statements are derived in
Supplemental Sec.~\ref{supp:corr}. Section~\ref{sec:coinent} returns to correlations, for the internal degrees of
freedom of bound and caged pairs.

\section{Spectral consequences: binding versus caging}
\label{sec:spectrum}

\begin{figure*}[t]
\centering
\includegraphics[width=\textwidth]{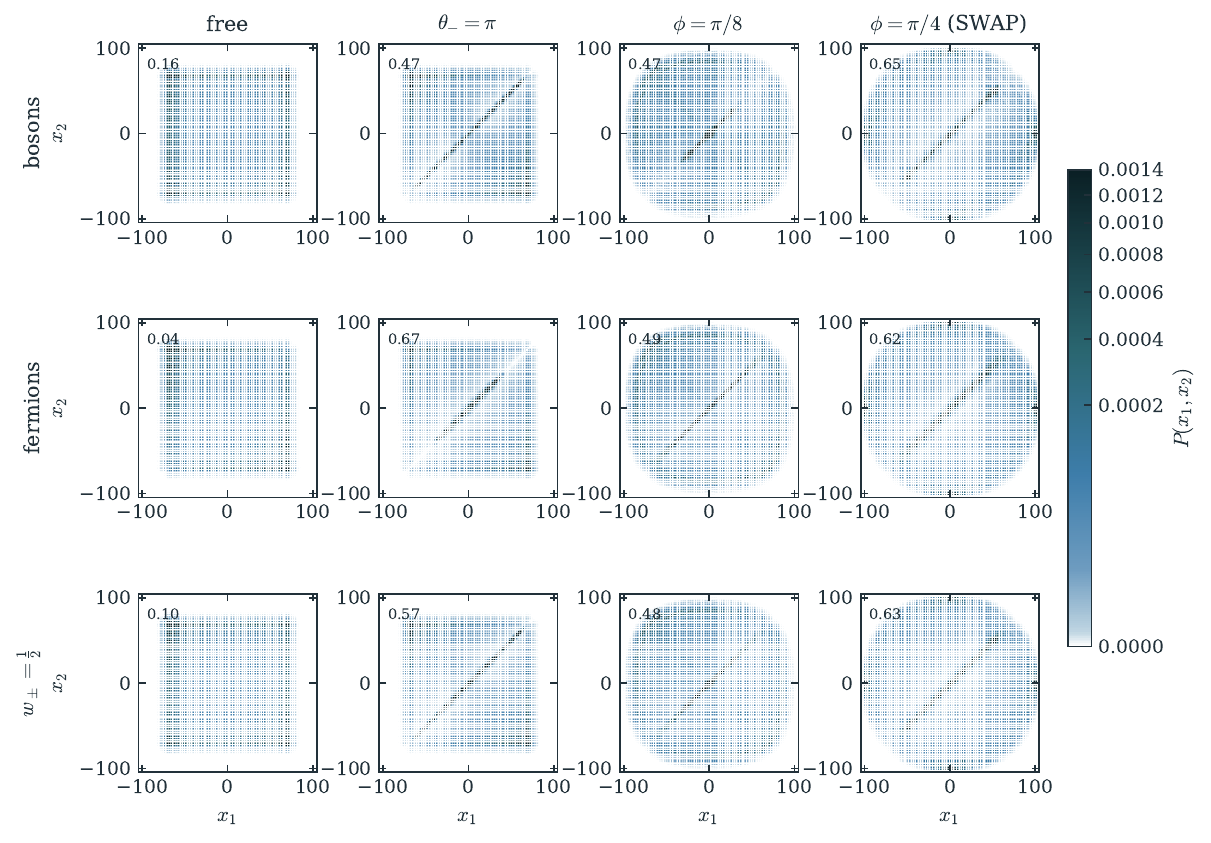}
\caption{\textbf{Real-space confinement for four interaction settings.} Joint distribution $P(x_1,x_2;t=100)$ from the initial state
$\ket{\up\dn}\ket{0,0}$. Rows: its $\Tz$ projection, its singlet projection,
and the unprojected initial state, which has $w_\pm=\tfrac12$. Columns: free walk;
opposite-spin collision phase $\theta_-=\pi$; uniform exchange $\phi=\pi/8$,
$\alpha=0$; the SWAP point $\phi=\pi/4$. Insets give $P(|r|\leq8)$. The colour
scale is shared and non-linear (power norm, $\gamma=0.35$). The third row is
$\tfrac12(P_{\rm B}+P_{\rm F})$ exactly.}
\label{fig:joint}
\end{figure*}

The selection rules identify which interaction can act, but a concentrated
joint distribution does not by itself identify the resulting mechanism.
Figure~\ref{fig:joint} illustrates the ambiguity. The opposite-spin collision
phase draws both statistics sectors towards the diagonal, and the SWAP point
confines both pairs strongly. In each column the unprojected initial state is the
weighted mean predicted by Eq.~\eqref{eq:weights}, so the real-space maps are
consistent with the preceding sections; they do not yet distinguish a
dispersive bound branch from a flat-band component. We therefore use the
Floquet spectrum to separate interaction-induced binding from kinematic
caging.

\subsection{Bloch reduction as a confinement diagnostic}

\begin{figure*}[t]
\centering
\includegraphics[width=\textwidth]{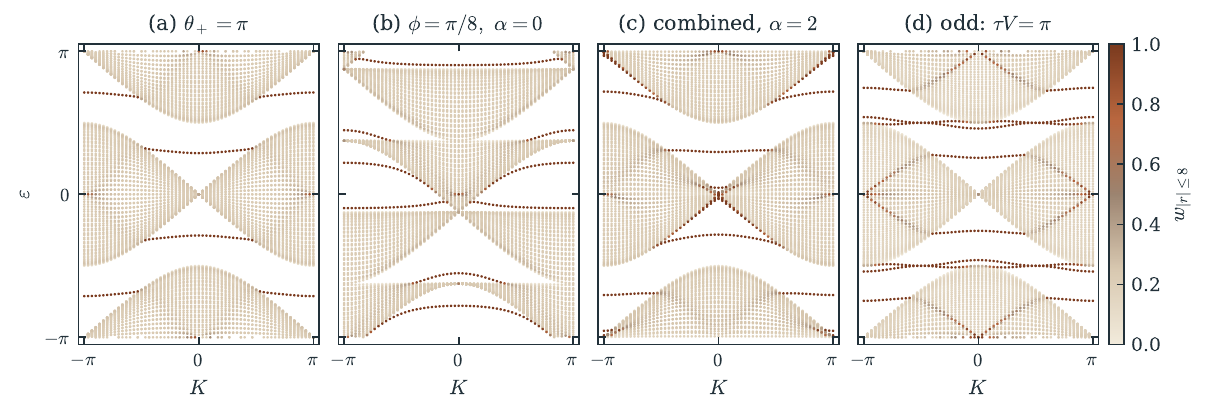}
\caption{\textbf{Quasi-energy bands of the relative motion.} Quasi-energies $\varepsilon(K)$ of $\mathcal W(K)$, coloured by the
weight within $|r|\leq8$, from cream (continuum) to dark clay (bound
pairs). (a) $\theta_+=\pi$; (b) $\phi=\pi/8$, $\alpha=0$;
(c) $\theta_+=\pi$, $\phi=\pi/8$, $\alpha=2$; (d) odd sector, $\tau V=\pi$.
Uniform exchange (b) deforms the continuum and does not detach isolated
branches.}
\label{fig:bands}
\end{figure*}

\begin{figure}[t]
\centering
\includegraphics[width=\columnwidth]{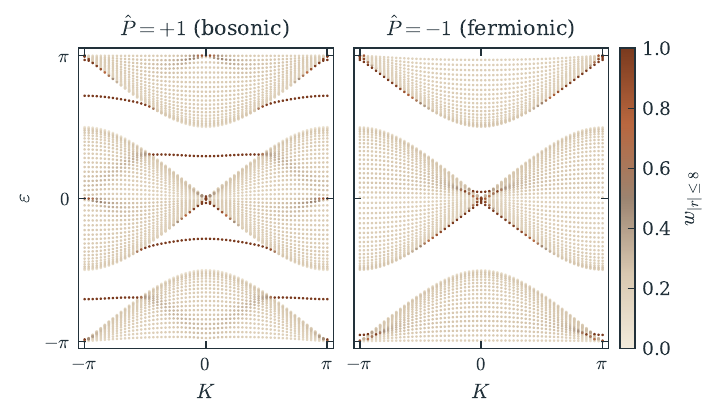}
\caption{\textbf{Bound branches resolved by exchange parity.} The even-sector spectrum of Fig.~\ref{fig:bands}(c) resolved by
exchange parity. The sectors have dimensions $2N_r\pm2$ (here $82$ and $78$). The bosonic
sector carries more bound branches, as expected from
Sec.~\ref{sec:structure}: $\theta_+$ acts only on the triplet.}
\label{fig:sector}
\end{figure}

Every layer is unchanged when both walkers are translated together,
$(x_1,x_2)\to(x_1+a,x_2+a)$, so the total quasi-momentum $K$ is conserved.
With the centre of mass $X=(x_1+x_2)/2$, the relative coordinate $r=x_1-x_2$
and $\Psi=e^{iKX}\psi(r)$, the step reduces to
\begin{gather}
\mathcal W(K)=\hat V(r)\,\hat S_K\,(C\otimes C),\label{eq:WK}\\
\hat S_K\ket{s_1s_2,r}=e^{-iK(d_1+d_2)/2}\ket{s_1s_2,r+d_1-d_2},\nonumber
\end{gather}
with $d_s=\pm1$ (Appendix~\ref{app:bloch}). When the two coins are aligned,
both walkers move the same way: the centre of mass moves and $r$ stays fixed.
When the coins are anti-aligned the walkers move apart or together, and $r$
changes while the centre of mass stays. The interaction acts on every coin
component at a given $r$; the same-spin phase, for instance, acts on the
aligned components at $r=0$. In this basis $\Pex=\hat\Pi_r\otimes\Pcoin$,
which does not depend on $K$. In the even sector used below, a relative ring
of $N_r$ sites splits into exchange sectors of dimensions $2N_r\pm2$; in the
odd sector the dimensions are $2N_r$ and $2N_r$
(Supplemental Sec.~\ref{supp:bloch}). This reduction, and
the use of the spectral weight of an initial state as a preparation probability,
follow Ref.~\cite{ahlbrecht2012}. Figures~\ref{fig:bands}
and~\ref{fig:sector} show the quasi-energy bands. For finite-range couplings,
bound branches separate from the continuum. Uniform exchange instead deforms
the continuum, as expected for a coupling of infinite range.

\subsection{Bosonic binding from a rank-two defect}

The same-spin phase acts only at $r=0$ and only on $\ket{\up\up}$ and
$\ket{\dn\dn}$. It is a defect on just two states, and this makes the
bound-state problem solvable. In each $K$ block $\mathcal W=\hat V\mathcal W_0$
with $\hat V=\ident+(e^{i\theta_+}-1)\hat Q$ and $\hat Q$ a rank-two
projector. An eigenvalue $\lambda=e^{i\varepsilon}$ in a gap of the free
spectrum is a bound state if and only if
\begin{equation}
\det\big[\ident_2-(e^{i\theta_+}-1)\big(\lambda G(\lambda)-\ident_2\big)\big]=0,
\label{eq:secular}
\end{equation}
where $G(\lambda)=\hat Q(\lambda-\mathcal W_0)^{-1}\hat Q$ is a $2\times2$
matrix given by a single integral over the relative momentum $q$ conjugate to
$m=r/2$ (Appendix~\ref{app:bloch}). The eigenvector is
$\psi=(\lambda-\mathcal W_0)^{-1}\varphi$ for the null vector $\varphi$ of the
bracket, and its decay length follows from the complex roots of
$\det[\lambda-\mathcal W_0(K,z)]=0$, a quadratic in $z=e^{iq}$. This is the
route~\cite{ahlbrecht2012,bisio2018,bisio2021}, applied to the
channel~\cite{mittal2026}. It shows that the bound pairs exist, gives
their dispersion and their size, and removes the need to decide by a spatial
threshold which states count as bound. The derivation, the normalization of
the bound states and the long-time limit of Eq.~\eqref{eq:pinf} are given in
Supplemental Sec.~\ref{supp:bound}.

\begin{figure*}[t]
\centering
\includegraphics[width=\textwidth]{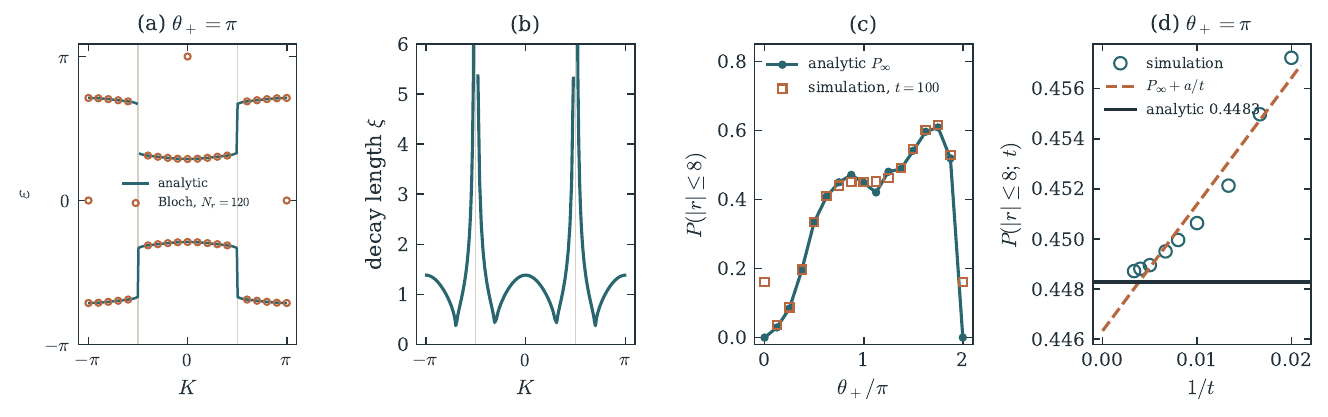}
\caption{\textbf{Bound pairs of the same-spin collision phase.} (a) Analytic branches
from Eq.~\eqref{eq:secular} (lines) and localized eigenvalues of
$\mathcal W(K)$ on a ring of $N_r=120$ (circles), at $\theta_+=\pi$; taupe:
windows where no pair is bound. (b) Decay length in lattice units of $r$.
(c) Analytic $\Pinf(8)$ (line) and simulated confinement at $t=100$ (squares)
against $\theta_+$, initial state $\ket{\chi\chi}\ket{0,0}$. (d) Simulated
confinement against $1/t$ at $\theta_+=\pi$, with one- and two-term inverse-time
fits and the analytic value.}
\label{fig:bound}
\end{figure*}

At $\theta_+=\pi$ the roots of Eq.~\eqref{eq:secular} agree with the localized
eigenvalues of $\mathcal W(K)$ to machine precision
[Fig.~\ref{fig:bound}(a)]. The
pairs are tightly bound, with decay lengths between one and about $1.3$
lattice spacings away from the merging points [Fig.~\ref{fig:bound}(b)].
Because $\hat Q$ acts only on triplet components, the pairs live entirely in
the bosonic sector. The branch sits near $\varepsilon=\pm0.29\pi$ at small
$|K|$ and near $\pm0.71\pi$ at $|K|\to\pi$. In between it merges with the
continuum: for $0.494\lesssim |K|/\pi\lesssim0.506$ no bound pair exists,
and the branch moves from one gap of the quasi-energy circle to the other. Bound
photons in periodic quantum circuits~\cite{morvan2022} are the closest
experimental analogue.

In the infinite, translation-invariant walk the dispersive scattering part
leaves any fixed relative-coordinate window (equivalently, its contribution
vanishes after long-time dephasing), whereas the point spectrum remains. The
asymptotic confinement is therefore
\begin{equation}
\Pinf(r_c)=\Big\langle\sum_b|\braket{b}{\Psi_0}|^2
\bra{b}\hat\Pi_{r_c}\ket{b}\Big\rangle_K,
\label{eq:pinf}
\end{equation}
summed over bound pairs $b$ and averaged over $K$; the total bound weight
$\Pb$ is the same average without $\hat\Pi_{r_c}$. For the symmetric initial state
$\ket{\chi\chi}\ket{0,0}$ at $\theta_+=\pi$, adaptive quadrature with
breakpoints at the merging points gives $\Pinf(8)=0.4483$ and $\Pb=0.4489$. The
two nearly coincide because the pairs are so compact. The simulated
confinement decreases slowly towards this value, from $0.4572$ at $t=50$
through $0.4506$ at $t=100$ to $0.4487$ at $t=300$, and extrapolates to
$0.4463$ with a $1/t$ correction or $0.4485$ with an additional $1/t^2$ term
[Fig.~\ref{fig:bound}(d)]. The analytic and simulated values agree to between
$0.04\%$ and $0.1\%$ when the two-term extrapolation and the $t=300$ value,
respectively, are compared with the spectral result; no localization
threshold enters at any stage.
Figure~\ref{fig:bound}(c) repeats the comparison across $\theta_+$. The
simulation at $t=100$ lies above $\Pinf$ by the scattering weight still inside
the window, which is $0.16$ at $\theta_+=0$ where no pair is bound. For the
collision-phase model~\cite{mittal2026} the bound weight is close to
the central-region plateau of about $0.45$ reported there, although the two
observables are not identical.

The merging point also explains why a spatial criterion fails. Suppose one
counts as bound every eigenstate with more than $90\%$ of its weight inside
$|r|\leq8$ and integrates on a uniform $K$ grid. The result drifts from
$0.4615$ at 12 points to $0.4454$ at 96 points, and is not monotone under
refinement, because states near the square-root edge at the merging point
change classification.

\subsection{The SWAP point: flat-band caging plus contact binding}
\label{sec:swap}

At $\phi_r=\pi/4$ for all $r\neq0$, with the contact couplings off, the
exchange layer is $e^{-i\pi/4}\,\mathrm{SWAP}$ at every nonzero separation
and the identity at $r=0$. We find that this layer can be written as a
product of three simple pieces: a global phase $e^{-i\pi/4}$, the coin swap
applied at every separation including $r=0$, and a contact term at $r=0$
that multiplies the triplet by $e^{i\pi/4}$ and the singlet by
$e^{5i\pi/4}$. The coin swap has a simple physical meaning. On a state of
exchange parity $\epsilon=\pm1$, swapping the coins is the same as swapping
the positions up to the sign $\epsilon$, so it acts as $\epsilon\Ppos$: a
reflection $r\to-r$ of the relative coordinate. This follows from
$\Pex=\Pcoin\Ppos$ and is satisfied exactly in the numerical construction
for both $\epsilon=+1$ and $\epsilon=-1$.

The reflection alone does not confine. A single walker whose direction is
reversed at every step still spreads ballistically. What confines the pair is
the band structure of the step combined with the reflection. Without the
contact term the model is translation invariant in $r$, and
$\mathcal W_R(K,q)=e^{-i\pi/4}\,\mathrm{SWAP}\,\hat S_K(q)\,(C\otimes C)$ has
two bands that are exactly flat, at $e^{-i\pi/4}$ and $e^{3i\pi/4}$, for all
$K$ and $q$ (to machine precision). The flat bands do not rely on the
Hadamard coin. For every coin angle $\vartheta$ the eigenvalues of
$\mathcal W_R$ are $\pm e^{-i\pi/4}$ and $e^{-i\pi/4}e^{\pm i\kappa}$, with
$\cos\kappa=\cos^2\!\vartheta\cos K+\sin^2\!\vartheta\cos q$
(Supplemental Sec.~\ref{supp:swap}). A flat band has zero group velocity, so
the part of the pair that lies in these bands cannot spread. The flat bands
host compact localized pair states on which $\mathcal W_R^2=e^{-i\pi/2}$.
This confinement is kinematic caging: it needs no attractive interaction and
is different from binding.

\begin{table}[b]
\caption{Pair confinement $P(|r|\leq8)$ at $t=100$ at the SWAP point, with and
without the contact term, and the weight of the initial state on the two flat
bands.}
\label{tab:swap}
\begin{ruledtabular}
\begin{tabular}{lccc}
initial state & full model & reflection only & flat-band weight\\
\hline
singlet & $0.616$ & $0.633$ & $0.64$\\
$\Tz$ & $0.654$ & $0.395$ & $0.36$\\
$\ket{\chi\chi}$ & $0.884$ & $0.395$ & $0.36$\\
\end{tabular}
\end{ruledtabular}
\end{table}

Table~\ref{tab:swap} separates the two effects. Without the contact term the
confinement settles close to the flat-band weight for every initial state. The
fermionic confinement is therefore almost entirely caging, and restoring the
contact phase slightly reduces it. For bosons the contact phase adds real
binding on top of the caging, by $0.26$ for $\Tz$ and $0.49$ for
$\ket{\chi\chi}$, so the bound fraction depends on the initial state even at equal
flat-band weight. In a two-dimensional photonic encoding the SWAP layer is a
linear-optical unitary on the four-dimensional coin, so the caging could be
observed directly~\cite{schreiber2012}.

\begin{figure*}[t]
\centering
\includegraphics[width=\textwidth]{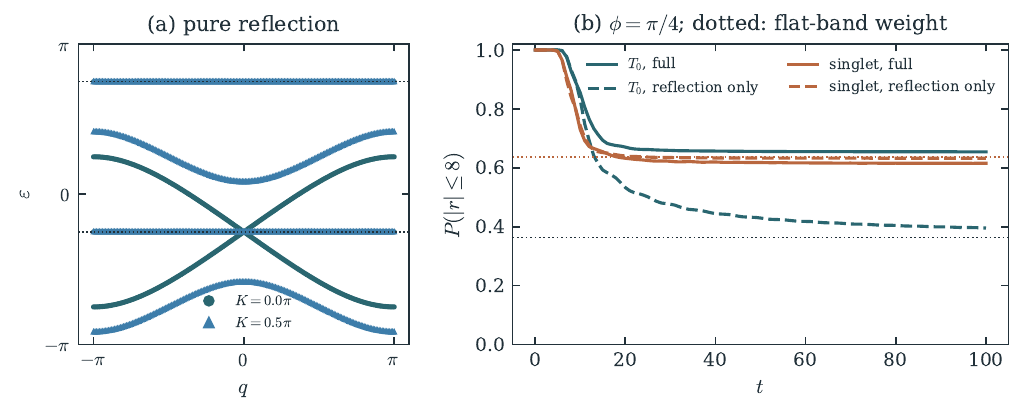}
\caption{\textbf{Flat-band caging and contact binding at the SWAP point.} (a) Bands of the reflection-only step at $K=0$ and
$K=\pi/2$; two are exactly flat (dotted). (b) Confinement against time for
the $\Tz$ and singlet initial states, with (solid) and without (dashed) the contact
term; dotted lines mark the flat-band weights of Table~\ref{tab:swap}.}
\label{fig:swap}
\end{figure*}

\subsection{Entanglement of bound and caged pairs}
\label{sec:coinent}

Binding and caging also entangle the walkers in different ways. We consider
first the internal degrees of freedom. The joint coin space of two walkers is
that of two qubits, and we quantify its entanglement by the
concurrence~$C$~\cite{wootters1998}. For identical walkers the coin of ``walker~1''
is not an observable, so we condition on positions. When the walkers are detected
at two different sites, the coins of the walker at $x_1$ and the walker at $x_2$
are in the pure state
$\ket{\psi_{x_1x_2}}\propto\sum_{s_1s_2}\Psi_{s_1s_2}(x_1,x_2)\ket{s_1s_2}$. We
average its concurrence over the confined pair,
\begin{equation}
\bar C_{\rm conf}=\frac{\sum'P(x_1,x_2)\,C(\psi_{x_1x_2})}{\sum'P(x_1,x_2)},
\label{eq:coinconc}
\end{equation}
where $\sum'$ runs over $x_1\neq x_2$ with $|x_1-x_2|\leq8$. This is the
entanglement that coin tomography conditioned on the detected positions would
verify, and it is defined in the same way for distinguishable and identical
walkers. For a free walk starting from a product state it vanishes at every step,
because $\Gamma(u)$ acts as $u\otimes u$.

\begin{figure*}[t]
\centering
\includegraphics[width=\textwidth]{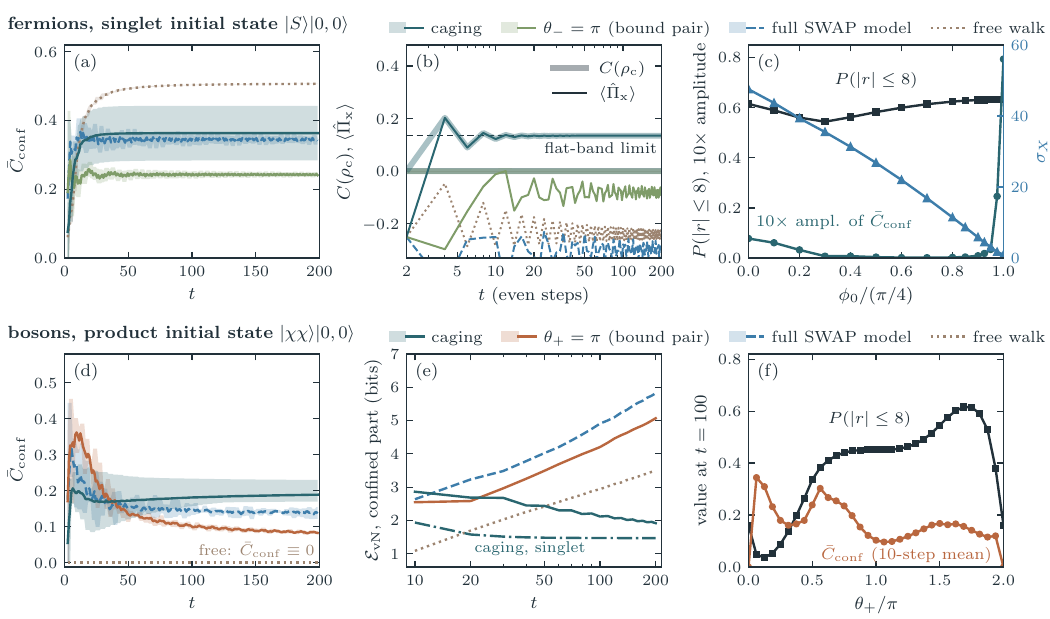}
\caption{\textbf{Entanglement of bound and caged pairs.} All panels use $t\leq200$ and the window $|r|\leq8$. Top row:
fermions, initial state $\ket{S}\ket{0,0}$; bottom row: product initial state
$\ket{\chi\chi}\ket{0,0}$. (a),(d)~Position-conditioned coin concurrence
$\bar C_{\rm conf}$, Eq.~\eqref{eq:coinconc}; lines are four-step means and bands
the range over four steps. The caged pair (reflection-only SWAP step) keeps
oscillating, while bound pairs ($\theta_\mp=\pi$, full SWAP model) relax; the free
walk from the product initial state stays at zero. (b)~Concurrence of the position-traced
coin state and the exchange overlap $\avg{\Ppos}$ at even steps. Only the caged
pair keeps $C(\rho_{\mathrm c})=\avg{\Ppos}>0$; dashed: flat-band limit.
(c)~From bound pair ($\phi_0=0$, full SWAP model) to cage ($\phi_0=\pi/4$):
confinement at $t=200$, period-two amplitude of $\bar C_{\rm conf}$
($t=161$--$200$), and centre-of-mass width $\sigma_X$ of the confined pair.
(e)~One-body entropy of the confined part. (f)~Confinement and
$\bar C_{\rm conf}$ at $t=100$ against $\theta_+$.}
\label{fig:coinent}
\end{figure*}

Figure~\ref{fig:coinent}(a) shows $\bar C_{\rm conf}$ for the singlet initial state. The
caged pair of the reflection-only SWAP step alternates between $0.443$ at even
and $0.284$ at odd steps and shows no decay up to $t=200$. The bound pairs of
$\theta_-=\pi$, and those of the full SWAP model, relax instead: the amplitude of
their period-two oscillation falls by a factor of about three between $t=20$ and
$t=200$. The difference is spectral. Coherences between the two flat bands
oscillate at the fixed frequency $\pi$ for every $(K,q)$ and never dephase,
whereas bound branches disperse in $K$. For the product initial state
$\ket{\chi\chi}\ket{0,0}$ [Fig.~\ref{fig:coinent}(d)] all internal entanglement is
created by the interaction. The same-spin phase produces
$\bar C_{\rm conf}=0.455$ within five steps, which relaxes to $0.083$ at $t=200$,
while the caged pair keeps oscillating.

Without position information the internal entanglement is fragile. The
conditional shift sends the four coin configurations to different sites, so the
position-traced state $\rho_{\mathrm c}=\mathrm{Tr}_{\rm x}\ket\Psi\bra\Psi$ keeps
coherence only where the walkers meet. For fermions, $\rho_{\mathrm c}$ has the
singlet fraction $F_S=\tfrac12(1+\avg{\Ppos})$, where $\avg{\Ppos}$ is the overlap
of the pair wave function with its spatial reflection (Supplemental
Sec.~\ref{supp:coin}). The two-qubit bound
$F_S\leq\tfrac12(1+C)$~\cite{verstraete2002} then gives
$C(\rho_{\mathrm c})\geq\avg{\Ppos}$. For the free walk, for $\theta_-=\pi$ and for
the full SWAP model, $\avg{\Ppos}$ is negative at late times and
$C(\rho_{\mathrm c})$ is zero after $t=12$ [Fig.~\ref{fig:coinent}(b)]. The caged
pair returns to contact at every even step, with probability $0.414$. At even
steps $C(\rho_{\mathrm c})=\avg{\Ppos}=0.1352$, the long-time value predicted by
the flat-band coherence, and at odd steps both vanish. Because the coin state at
contact is fixed by statistics, this quantity describes the pair spin; it should
not be read as entanglement shared by separated walkers~\cite{wiseman2003}.

The two mechanisms can be connected continuously by applying the on-site
exchange with an angle $\phi_0$ between $\pi/4$, the reflection-only step, and
$0$, the full SWAP model [Fig.~\ref{fig:coinent}(c)]. The confinement of the
singlet initial state then stays between $0.54$ and $0.63$, so a real-space measurement
cannot distinguish the two. The period-two amplitude of $\bar C_{\rm conf}$
falls by a factor of three when $\phi_0$ deviates from $\pi/4$ by $2.5\%$, and the
centre-of-mass width of the confined pair grows from $0.94$ to $47.5$. The
contact term turns caged compact states into mobile bound pairs, and the internal
entanglement records the conversion.

The walker--walker entanglement of the confined part separates the two
mechanisms as well [Fig.~\ref{fig:coinent}(e)]. When the confined pair moves, its
centre of mass spreads while its size stays bounded, and the one-body entropy
grows logarithmically, from $3.49$ to $5.07$ bits between $t=50$ and $t=200$ for
$\theta_+=\pi$. A caged pair is compact in both coordinates, and its entropy
saturates, at $1.47$ bits for the singlet initial state. The internal entanglement, on
the other hand, does not measure the amount of binding: across a scan of
$\theta_+$ the largest $\bar C_{\rm conf}$ occurs where the confinement is
weakest [Fig.~\ref{fig:coinent}(f)]. The mechanism shows in the time dependence:
a persistent oscillation and saturation for caging, against relaxation and growth
for binding. In the odd sector, finally, the staggered sign
of Eq.~\eqref{eq:stagger} is diagonal in position, so the coin entanglement of
bosons and fermions is identical, like their position statistics.

\section{Robustness of the two null tests}
\label{sec:robust}

\begin{figure*}[t]
\centering
\includegraphics[width=\textwidth]{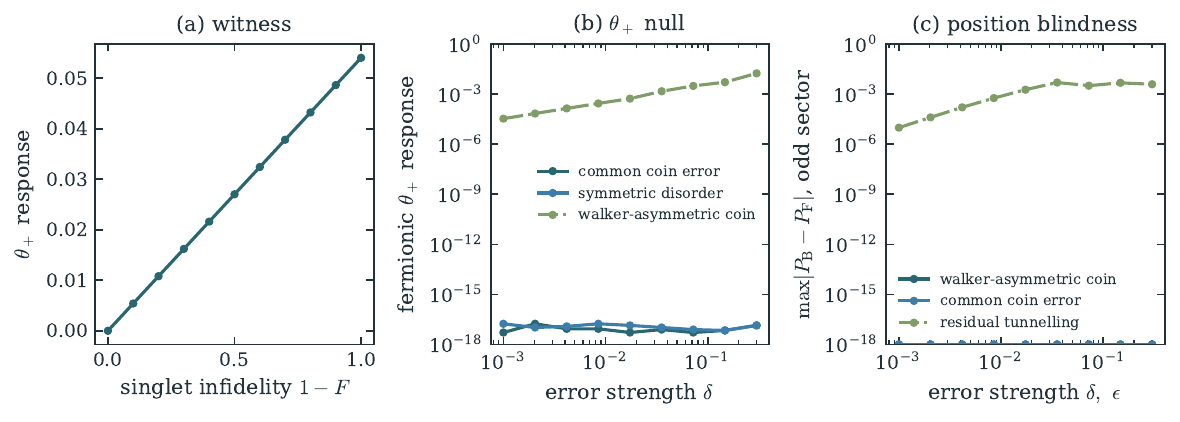}
\caption{\textbf{Robustness of the two null tests.} All panels are at $t=60$. (a) Response to $\theta_+=\pi$ of the initial state
$\sqrt F\ket{S}+\sqrt{1-F}\ket{\Tz}$, linear in $1-F$. (b) Fermionic response
to $\theta_+$ under a common coin error, symmetric static phase disorder, and
a walker-asymmetric coin; only the last breaks the null. (c) Odd-sector
difference $\max|P_{\rm B}-P_{\rm F}|$ under walker-asymmetric and common coin
errors, which leave it at zero, and under residual tunnelling, which breaks
it. Points at the floor are exact zeros.}
\label{fig:robust}
\end{figure*}

The two-filter picture predicts two exact zeros: fermions do not respond to
$\theta_+$, and the odd-sector position distributions of the two exchange
projections do not differ. Their numerical value is the same, but their
protection is not. Perturbing the model therefore provides a direct test of
the proposed organization: an error should lift only the null associated with
the symmetry it breaks. Figure~\ref{fig:robust} confirms this separation.

The $\theta_+$ null rests on exchange symmetry. A coin error that is the same
for both walkers, and static on-site phase disorder that is the same for
both, leave the fermionic response at zero, to machine precision, at every strength
tested. A coin that differs between the walkers breaks the symmetry, and the
response grows from $3.43\times10^{-5}$ at an asymmetry of $10^{-3}$ to
$1.78\times10^{-2}$ at $0.3$. Imperfect preparation enters through the
weights: the response of $\sqrt F\ket{S}+\sqrt{1-F}\ket{\Tz}$ is exactly
linear in the singlet infidelity $1-F$ [Fig.~\ref{fig:robust}(a)], and this
linearity is what allows the sweep to measure the singlet fidelity.

The position blindness rests on parity, not on exchange symmetry. The
staggered-sign relation, Eq.~\eqref{eq:stagger}, needs only linearity and the
$\pm1$ shift. It therefore survives walker-dependent coins exactly, and every
weight $w_\pm$ gives the same distribution, so partial distinguishability is
irrelevant. What breaks it is residual tunnelling between neighbouring sites
during a step, which destroys the sublattice locking: the difference grows
from $9.90\times10^{-6}$ at a tunnelling amplitude of $10^{-3}$ to
$3.94\times10^{-3}$ at $0.3$.

The practical consequence is a symmetry-resolved error budget. An experiment
using the $\theta_+$ null must control walker asymmetry and state preparation
(Supplemental Sec.~\ref{supp:robust}); common-mode coin errors and symmetric
phase disorder are harmless. A test of position blindness must instead
suppress residual tunnelling between sublattices, but it can tolerate unequal
coins. The two nulls are therefore complementary diagnostics rather than two
versions of the same effect.

\clearpage
\section{Discussion and conclusion}
\label{sec:discussion}

In this work, the two-particle walk is organized by two independent filters. The exchange
symmetry reduces a local $U(4)$ coin interaction to a bosonic $U(3)$ triplet
block and a fermionic singlet phase, and relative-coordinate parity selects
which interaction distances a given initial state can reach. These rules explain why
on-site coin flips and the same-spin collision phase are bosonic channels,
why a strict nearest-neighbour exchange vanishes for walkers initialized on the same sublattice,
and why opposite-sublattice projections share their position statistics while
their momentum maps are displaced by $\pi$. Building on the bound-state and
parity results~\cite{ahlbrecht2012,stefanak2006}, they resolve the
coin-flip question~\cite{mittal2026} and account for the odd-separation
equality~\cite{yamagishi2026}. Spectrally, the same-spin phase binds
compact bosonic molecules through a rank-two secular determinant, whereas the
SWAP point combines statistics-independent flat-band caging with contact
binding that mainly affects bosons. The two mechanisms also leave different entanglement signatures, a persistent
period-two oscillation of the internal entanglement and a saturating
walker--walker entropy for caging, against relaxation and logarithmic growth for
binding, so the mechanism can be identified without spectroscopy. Each exact null is lifted only when its
own protecting rule is broken, so a $\theta_+$ sweep detects triplet
contamination and momentum-resolved odd-sector maps detect sublattice
leakage. The analysis assumes unit shifts and bosonic or fermionic exchange;
anyons~\cite{kwan2024} require a different exchange construction. Within this scope, the two rules give experiments a practical way to identify which interaction they have actually realized.

The framework presented for both filters can be extended to $N$ walkers without approximation, because the
second-quantized step of Eq.~\eqref{eq:step} is defined for any particle number.
When $k$ identical walkers share a site, the spatial permutation acts trivially,
so a local coin operation must commute with the permutations of their coins. By
Schur--Weyl duality, bosons then see only the fully symmetric block, $U(k+1)$ for
two-level coins, and fermions only the fully antisymmetric one, which is empty
for $k\geq3$. For spin-$\tfrac12$ fermions the singlet phase $\theta_-$ is
therefore the entire on-site interaction at any particle number. The parity
filter becomes a superselection rule for the sublattice pattern of the initial state:
contact couplings act only between walkers initialized on the same sublattice, and
odd-range couplings only between walkers on different sublattices. Position and
coin probabilities then depend on the statistics only through exchanges within a
sublattice, and Eq.~\eqref{eq:stagger} is the two-walker case of this statement.
Label-insensitive detection resolves every $S_N$ symmetry sector, including mixed
sectors that respond to $\theta_+$, so a vanishing response to $\theta_+$
certifies full antisymmetry. Direct propagation of three walkers confirms these
statements to machine precision. The confinement results carry over
less directly. The same-spin phase is no longer a finite-rank defect: three
bosons at $\theta_+=\pi$ form a bound pair while the third walker escapes, and we
see no trimer plateau up to $t=56$. For translation-invariant mixing steps we
find relative-flat bands only for even $N$, in searches up to $N=8$. The
few-body spectral problems behind these observations are left for future work.

\section*{Data availability}

The simulation code, figure-generating notebooks, and processed numerical data underlying this work are available on Zenodo in the accompanying reproducibility archive. No external experimental data were used.

\section*{Author contributions}
KS, AV, and TC contributed equally to this work. All conceptual ideas and
theoretical formulations were conceived solely by the authors. KS, AV, and TC
independently performed all derivations. CMC supervised the work. All authors
reviewed the results and approved the final version of the manuscript.

\begin{acknowledgments}
We acknowledge funding support from the National Quantum Mission (NQM), an initiative of the Department of Science and Technology, Govt. of India. We also acknowledge generative-AI tools, specifically Claude (Anthropic), it was used to improve code
performance, structure the final version of the simulation codes, and assist
with reviewing the results. 
\end{acknowledgments}

\appendix

\section{Reduction of the exchange layer}
\label{app:vex}

For $\ket{\Psi}=\adag{x,s_1}\adag{y,s_2}\ket{0}$ with $x\neq y$, the
annihilator in $\Svec{x}$ must remove the particle at $x$, and for either
statistics
$\Svec{x}^{a}\ket{\Psi}=\tfrac12\sum_s\sigma^a_{ss_1}\adag{x,s}\adag{y,s_2}\ket{0}$:
$\Svec{x}$ acts as $\tfrac12\vec\sigma$ on the coin of the walker at $x$.
Hence $\Svec{x}\!\cdot\!\Svec{y}\to\tfrac14\vec\sigma_1\!\cdot\!\vec\sigma_2$.
Only the terms $(x,y)=(p_1,p_2)$ and $(p_2,p_1)$ of the double sum contribute,
so the exponent of Eq.~\eqref{eq:vex} becomes
$-2i\cdot2\cdot\phi_r\cdot\tfrac14\vec\sigma_1\!\cdot\!\vec\sigma_2
=-i\phi_r\vec\sigma_1\!\cdot\!\vec\sigma_2$. With
$\vec\sigma_1\!\cdot\!\vec\sigma_2=2\,\mathrm{SWAP}-\ident$, equal to $+1$ on
the triplet and $-3$ on the singlet,
$e^{-i\phi_r\vec\sigma_1\cdot\vec\sigma_2}=e^{-i\phi_r}(\ident-\PS)+e^{3i\phi_r}\PS
=e^{-i\phi_r}[\ident+(e^{4i\phi_r}-1)\PS]$, which at $\phi_r=\pi/4$ is
$e^{-i\pi/4}(\ident-2\PS)=e^{-i\pi/4}\,\mathrm{SWAP}$.

\section{Bloch reduction and the secular determinant}
\label{app:bloch}

With $(\hat S\Psi)(x_1,x_2)=\Psi(x_1-d_1,x_2-d_2)$ and $\Psi=e^{iKX}\psi(r)$,
the arguments become $X-(d_1+d_2)/2$ and $r-(d_1-d_2)$, which gives
Eq.~\eqref{eq:WK}: in the coin order $(\up\up,\up\dn,\dn\up,\dn\dn)$ the
shift multiplies the aligned components by $e^{\mp iK}$ and translates the
anti-aligned ones by $\pm2$ in $r$. On the even sublattice, with $m=r/2$ and
$\ket{q}=\sum_m e^{iqm}\ket{m}$, the free step is
$\mathcal W_0(K,q)=\mathrm{diag}(e^{-iK},e^{-iq},e^{iq},e^{iK})\,(C\otimes C)$.

For $\mathcal W=\hat V\mathcal W_0$ with $\hat V=\ident+D$ and
$D=(e^{i\theta_+}-1)\hat Q$, the eigenvalue equation
$\mathcal W\psi=\lambda\psi$ reads $(\lambda-\mathcal W_0)\psi=D\mathcal W_0\psi$.
For $\lambda$ outside the spectrum of $\mathcal W_0$, set
$\varphi=\hat Q\mathcal W_0\psi$; then
$\psi=(e^{i\theta_+}-1)(\lambda-\mathcal W_0)^{-1}\varphi$ and, applying
$\hat Q\mathcal W_0$ and using
$\mathcal W_0(\lambda-\mathcal W_0)^{-1}=\lambda(\lambda-\mathcal W_0)^{-1}-\ident$,
\begin{equation}
\big[\ident_2-(e^{i\theta_+}-1)\big(\lambda G(\lambda)-\ident_2\big)\big]\varphi=0,
\end{equation}
with $G(\lambda)=\int_{-\pi}^{\pi}\tfrac{dq}{2\pi}\,
[\lambda-\mathcal W_0(K,q)]^{-1}$ restricted to $(\up\up,\dn\dn)$. This is
Eq.~\eqref{eq:secular}. Because $\det[\lambda-\mathcal W_0(K,z)]$ contains
$z=e^{iq}$ only through one factor $z$ and one factor $z^{-1}$, $z$ times it
is a quadratic, whose root inside the unit circle sets the decay
$|\psi(m)|\sim|z_<|^{|m|}$.

\section{Numerical details and checks}
\label{app:num}

Real-space simulations use a lattice $|x|\leq t+4$, which the light cone never
reaches. The two-particle implementation agrees with an explicit Fock-space
construction on five sites, built from the occupation basis with the bosonic
$\sqrt{n+1}$ factors and the fermionic Jordan-Wigner signs, to
machine precision, and it reproduces the walker-walker entropy of $4.213$
bits reported in Ref.~\cite{mittal2026} for $\theta_+=\pi$.

The analytic weights use $4096$ momentum points for $G(\lambda)$ and adaptive
quadrature in $K$ with breakpoints at the merging points; a uniform grid of
$96$ points in $K$ gives $0.4454$ instead of $0.4483$, because of the
square-root edge. The numerical diagonal ensemble, computed from all
eigenstates of $\mathcal W(K)$ with degenerate eigenvalues grouped into
eigenspace projectors, converges onto the analytic value as $1/N_r$: at
$K=0.1\pi$ its excess is $0.080$ for $N_r=120$ and $0.041$ for $N_r=240$,
which is the weight a finite ring cannot remove from the window. Grouping
matters, because Schur vectors inside a degenerate subspace are arbitrary.
The relative ring is periodic without the $K$-dependent twist that an exact
two-particle ring would carry; this affects only extended states, and the
convergence in $N_r$ confirms that the bound pairs are insensitive to it.
The simulated confinement is extrapolated from $t=100$ to $300$.

All exact identities stated in
the main text (the block rule, Eq.~\eqref{eq:blocks}; the mixture rule,
Eq.~\eqref{eq:weights}; the staggered-sign relation and the momentum shift,
Eqs.~\eqref{eq:stagger} and~\eqref{eq:kshift}; the flat bands at the SWAP
point; and the secular roots, Eq.~\eqref{eq:secular}) were verified
numerically to machine precision, i.e.\ the residual deviations are at the
level of double-precision round-off. Wherever an effect is expected to be
present, we also report the corresponding nonzero control value in the text.

\bibliography{references}

\input{supplement}

\end{document}

%% file: supplement.tex

\clearpage
\onecolumngrid

\newcounter{suppsec}
\renewcommand{\thesuppsec}{S\arabic{suppsec}}
\newcommand{\suppsection}[1]{%
  \refstepcounter{suppsec}%
  \section*{\thesuppsec.\ #1}}
\setcounter{equation}{0}
\renewcommand{\theequation}{S\arabic{equation}}

\begin{center}
{\large\bfseries Supplemental Material}\\[4pt]
{\bfseries Interaction selection rules in two-particle discrete-time quantum
walks}
\end{center}

\noindent
This Supplemental Material gives the derivations behind the results of the
main text. Each section can be read on its own. We use the notation of
Sec.~\ref{sec:model}. Two-particle states are written in first quantization as
$\Psi(n_1,n_2)$ with $n_j=(x_j,s_j)$, and the exchange operator is
$\Pex=\Pcoin\Ppos$, with $\Pcoin$ swapping the coins and $\Ppos$ swapping the
positions. Equations of the main text are referred to by their main-text
numbers; equations of this supplement carry the prefix~S.

\suppsection{Second quantization and exchange symmetry of the step}
\label{supp:fock}

\paragraph*{Fock lift.} A two-particle state is
$\ket{\Psi}=\tfrac{1}{\sqrt2}\sum_{n_1,n_2}\Psi(n_1,n_2)\,
\adag{n_1}\adag{n_2}\ket{0}$, with $\Psi$ symmetric for bosons and
antisymmetric for fermions. Applying Eq.~\eqref{eq:gamma} to both creation
operators,
\begin{equation}
\Gamma(u)\ket{\Psi}=\tfrac{1}{\sqrt2}\sum_{n_1,n_2}\Psi(n_1,n_2)
\sum_{m_1,m_2}u_{m_1n_1}u_{m_2n_2}\,\adag{m_1}\adag{m_2}\ket{0},
\end{equation}
so the new amplitude is $\Psi'(m_1,m_2)=\sum u_{m_1n_1}u_{m_2n_2}
\Psi(n_1,n_2)$, i.e.\ $\Psi'=(u\otimes u)\Psi$. Each particle performs the
single-particle step independently, which is the physical content of a
non-interacting walk.

\paragraph*{The step preserves the mode algebra.} Eq.~\eqref{eq:isometry}
shows that the transformed operators $\hat b_m$ obey the canonical relations
if and only if $u^\dagger u=\ident$. For the walk,
$u=S(\ident\otimes C)$ with $C$ unitary and $S$ a permutation of the modes,
so $u$ is unitary.

\paragraph*{Every layer commutes with exchange.} In first quantization:
\begin{itemize}
\item $\Gamma(u)$ acts as $u\otimes u$, and swapping the two factors leaves
$u\otimes u$ unchanged, so $\Pex(u\otimes u)\Pex=u\otimes u$.
\item $\Vcoll$, $\Vex$ and $\Wop$ are exponentials of operators built from
$\nop{x,s}$ and $\Svec{x}$. These are sums of one-body operators
($\nop{x,s}=\sum_j\ket{x,s}_j\bra{x,s}_j$, and similarly for $\Svec{x}$) or
products of such sums, so they are symmetric under relabelling the
particles.
\end{itemize}
Therefore $[\Uf,\Pex]=0$. The eigenvalues $\Pex=\pm1$ are conserved, and an
initial state with definite exchange parity keeps it at all times. All layers are
also built from $\adag{}\aop{}$ pairs in normal order, so they conserve the
particle number.

\suppsection{Two-particle form of the interaction layers}
\label{supp:layers}

\paragraph*{Collision phase.} When the two particles are on different sites,
every $\nop{x,s}$ is $0$ or $1$ and no site holds two particles, so
$\Dpar=\Dperp=0$ and $\Vcoll=\ident$. When both are on site $x$ there are two
cases.
\begin{itemize}
\item Equal coins, e.g.\ $\tfrac1{\sqrt2}(\adag{x,\up})^2\ket{0}$ (bosons
only). Here $\nop{x,\up}=2$, so $\Dpar=\tfrac12\cdot2\cdot1=1$ and $\Dperp=0$.
The phase is $e^{i\theta_+}$.
\item Opposite coins, $\adag{x,\up}\adag{x,\dn}\ket{0}$. Here
$\nop{x,\up}=\nop{x,\dn}=1$, so $\Dpar=0$ and $\Dperp=1$. The phase is
$e^{i\theta_-}$.
\end{itemize}
In first quantization the collision phase therefore acts at $r=0$ as the coin
matrix
\begin{equation}
O(\theta_+,\theta_-)=\mathrm{diag}\big(e^{i\theta_+},e^{i\theta_-},
e^{i\theta_-},e^{i\theta_+}\big)\qquad
\text{in the order }(\up\up,\up\dn,\dn\up,\dn\dn).
\label{eq:S-O}
\end{equation}
It is diagonal and symmetric under the coin swap, so on the triplet
$(\up\up,\Tz,\dn\dn)$ it is $\mathrm{diag}(e^{i\theta_+},e^{i\theta_-},
e^{i\theta_+})$ and on the singlet it is $e^{i\theta_-}$. This gives
$\theta_S=\theta_-$.

\paragraph*{Why fermions do not feel $\theta_+$.} For fermions
$(\adag{x,s})^2=0$, so $\nop{x,s}\in\{0,1\}$ and
$\nop{x,s}(\nop{x,s}-1)=0$ for every state. Hence $\Dpar\equiv0$ as an
operator on the fermionic Fock space, and $e^{i\theta_+\Dpar}=\ident$ for any
$\theta_+$ and any coin. This is the Pauli principle written as an operator
identity.

\paragraph*{Hubbard layer.} Using $\nop{x}=\nop{x,\up}+\nop{x,\dn}$,
\begin{equation}
\tfrac12\nop{x}(\nop{x}-1)
=\tfrac12\nop{x,\up}(\nop{x,\up}-1)+\tfrac12\nop{x,\dn}(\nop{x,\dn}-1)
+\nop{x,\up}\nop{x,\dn}
=\Dpar(x)+\Dperp(x).
\label{eq:S-hub}
\end{equation}
So $e^{-i\tau U\sum_x\frac12\nop{x}(\nop{x}-1)}=e^{-i\tau U(\Dpar+\Dperp)}$.
Combined with $\Vcoll$ this is the replacement
$\theta_\pm\to\theta_\pm-\tau U$, which shows that $U$ adds nothing once both
collision phases are present. The nearest-neighbour term
$V\nop{x}\nop{x+1}$ equals $V$ when the walkers are at $|r|=1$ and zero
otherwise, so it multiplies the $|r|=1$ amplitudes by $e^{-i\tau V}$.

\paragraph*{Heisenberg exchange.} Appendix~\ref{app:vex} shows that for
$x_1\neq x_2$ the layer acts as $e^{-i\phi_r\vec\sigma_1\cdot\vec\sigma_2}$.
The key facts used below are
\begin{equation}
\vec\sigma_1\!\cdot\!\vec\sigma_2=2\,\mathrm{SWAP}-\ident
=\begin{cases}+1 & \text{triplet},\\ -3 & \text{singlet},\end{cases}
\qquad
e^{-i\phi_r\vec\sigma_1\cdot\vec\sigma_2}
=e^{-i\phi_r}(\ident-\PS)+e^{3i\phi_r}\PS .
\label{eq:S-ss}
\end{equation}

\suppsection{Block structure of local interactions}
\label{supp:blocks}

\paragraph*{Commutation with exchange.} A local interaction
$\hat V=\ident+(O-\ident)\otimes\hat\Pi_0$ acts only when both walkers are on
the same site; $\hat\Pi_0$ projects on $x_1=x_2$. For identical particles the
Hamiltonian, and therefore $\hat V$, cannot distinguish the particles, so
$[\hat V,\Pex]=0$. Since $\Ppos\hat\Pi_0=\hat\Pi_0$ (swapping two equal
positions does nothing),
\begin{equation}
\Pex\hat V\Pex=\ident+(\Pcoin O\Pcoin-\ident)\otimes\hat\Pi_0,
\end{equation}
so $[\hat V,\Pex]=0$ is the same as $[O,\Pcoin]=0$.

\paragraph*{Block form.} $\Pcoin$ is Hermitian with eigenvalues $+1$ on the
three triplet states
$\{\ket{\up\up},\ket{\Tz},\ket{\dn\dn}\}$ and $-1$ on the singlet
$\ket{S}=(\ket{\up\dn}-\ket{\dn\up})/\sqrt2$. An operator commuting with
$\Pcoin$ maps each eigenspace into itself. Hence $O=O_T\oplus e^{i\theta_S}$
with $O_T\in U(3)$ and one phase on the singlet, as in Eq.~\eqref{eq:blocks}.

\paragraph*{Which block each statistics sees.} At $x_1=x_2=x$ the
two-particle amplitude reduces to a coin vector $c_{s_1s_2}=\Psi(x s_1,x s_2)$.
Bosons require $\Psi(n_1,n_2)=\Psi(n_2,n_1)$, so $c_{s_1s_2}=c_{s_2s_1}$: the
coin vector lies in the triplet. Fermions require the opposite sign, so
$c$ lies in the singlet. Hence bosons on the same site only ever meet $O_T$,
and fermions only ever meet $e^{i\theta_S}$. Distinguishable walkers have no
constraint on $c$ and meet all of $O\in U(4)$.

\paragraph*{Parameter count.} $U(4)$ has $16$ real parameters. $U(3)$ has
$9$ and a phase has $1$.

\paragraph*{Generator form and the singlet phase.} Expand
$O=e^{iH}$, $H=\sum_{i,j=0}^{3}h_{ij}\,\sigma_i\otimes\sigma_j$ with real
$h_{ij}$ and $\sigma_0=\ident$. Because
$\Pcoin(\sigma_i\otimes\sigma_j)\Pcoin=\sigma_j\otimes\sigma_i$ and the
sixteen products are linearly independent, $[H,\Pcoin]=0$ requires
$h_{ij}=h_{ji}$. That leaves $10$ real numbers, matching $9+1$.

To find $\theta_S$, use that the singlet has total spin zero,
$(\sigma_k\otimes\ident+\ident\otimes\sigma_k)\ket{S}=0$ for $k=1,2,3$. Then
$(\sigma_k\otimes\ident)\ket{S}=-(\ident\otimes\sigma_k)\ket{S}$ and
\begin{equation}
(\sigma_k\otimes\sigma_l)\ket{S}
=(\ident\otimes\sigma_l)(\sigma_k\otimes\ident)\ket{S}
=-(\ident\otimes\sigma_l\sigma_k)\ket{S}.
\end{equation}
Adding the $(k,l)$ and $(l,k)$ terms and using
$\{\sigma_k,\sigma_l\}=2\delta_{kl}$,
\begin{equation}
(\sigma_k\otimes\sigma_l+\sigma_l\otimes\sigma_k)\ket{S}
=-2\delta_{kl}\ket{S}.
\end{equation}
The mixed terms $h_{0k}(\ident\otimes\sigma_k+\sigma_k\otimes\ident)$ annihilate
$\ket{S}$, and $h_{00}\,\ident\otimes\ident$ gives $h_{00}$. Collecting,
\begin{equation}
H\ket{S}=\big(h_{00}-h_{11}-h_{22}-h_{33}\big)\ket{S},
\qquad\text{so}\qquad
\theta_S=h_{00}-h_{11}-h_{22}-h_{33}.
\end{equation}

\paragraph*{Consequences.}
\begin{enumerate}
\item \emph{Coin flips.} $\ket{\up\up}\leftrightarrow\ket{\dn\dn}$ and
$\ket{\up\up}\leftrightarrow\ket{\Tz}$ are rotations inside the triplet.
They change $O_T$ and leave $\theta_S=0$, so fermions are unaffected.
\item \emph{Collision phase.} From Eq.~\eqref{eq:S-O},
$O_T=\mathrm{diag}(e^{i\theta_+},e^{i\theta_-},e^{i\theta_+})$ and
$\theta_S=\theta_-$; $\theta_+$ does not appear in the singlet block.
\item \emph{On-site exchange.} By Eq.~\eqref{eq:S-ss},
$e^{-i\phi\vec\sigma_1\cdot\vec\sigma_2}$ is $e^{-i\phi}\ident_3$ on the
triplet and $e^{3i\phi}$ on the singlet. For bosons this is the same as an
on-site Hubbard term with $\tau U=\phi$ (which gives $e^{-i\tau U}$); for
fermions it is the collision phase $\theta_-=3\phi$.
\end{enumerate}
None of these steps uses the coin $C$, so they hold for every coin angle
$\vartheta$, and indeed for any single-particle step.

\suppsection{Discrete relations in parameter space}
\label{supp:sym}

\paragraph*{Shift of the uniform exchange.} At $\alpha=0$ all off-site pairs
carry the same $\phi_r=\phi$. Replacing $\phi\to\phi+\pi/2$ multiplies each
off-site block by $e^{-i(\pi/2)\vec\sigma_1\cdot\vec\sigma_2}$. By
Eq.~\eqref{eq:S-ss} this is $e^{-i\pi/2}=-i$ on the triplet and
$e^{3i\pi/2}=-i$ on the singlet, i.e.\ the scalar $-i$. On-site pairs ($r=0$)
are not touched by $\Vex$. Shifting both collision phases by
$\theta_\pm\to\theta_\pm-\pi/2$ multiplies every on-site pair by $e^{-i\pi/2}=-i$
as well. With both shifts every two-particle configuration acquires the same
factor $-i$ per step, which is a global phase and has no observable effect.
(Note the minus sign: the shift $\theta_\pm\to\theta_\pm+\pi/2$ would give $+i$
on-site and $-i$ off-site, which is not a global phase.)

\paragraph*{Complex conjugation.} In the position--coin basis the matrices
$C$, $S$ and $\vec\sigma_1\!\cdot\!\vec\sigma_2=2\,\mathrm{SWAP}-\ident$ are
real, and $\Dpar,\Dperp,\nop{x}$ are real and diagonal. Taking the complex
conjugate of each layer flips the sign of every phase:
\begin{equation}
\Uf(\theta_\pm,\phi,\tau)^{*}=\Uf(-\theta_\pm,-\phi,-\tau).
\end{equation}
Hence $[\Uf(\theta_\pm,\phi,\tau)^{t}\Psi_0]^{*}
=\Uf(-\theta_\pm,-\phi,-\tau)^{t}\Psi_0^{*}$, and all probabilities agree.
For a real initial state, $\Psi_0^*=\Psi_0$, so the evolution at $\theta$ and at
$-\theta\equiv2\pi-\theta$ gives the same probabilities, provided $\phi$ and
$\tau$ are also reversed (or vanish). This is the origin of the mirror
symmetry about $\theta_-=\pi$ in Fig.~\ref{fig:entangle}(a).

\suppsection{Parity selection rule}
\label{supp:parity}

Each step moves each walker by exactly $d_j=\pm1$, so after $t$ steps
$x_j(t)=x_j(0)+\sum d_j$ and $x_j(t)\equiv x_j(0)+t\pmod2$. The relative
coordinate changes by $d_1-d_2\in\{0,\pm2\}$ and keeps its parity. No layer
moves the walkers, so this holds with all interactions on.

\paragraph*{Active couplings.} A coupling acting at separation $|r|$ can only
matter if that separation is visited.
\begin{itemize}
\item Even sector ($r$ even): $r=0$ is visited, so $\theta_\pm$ and $U$
act; $|r|=1$ is never visited, so $V$ is inactive; the exchange acts through
$\phi_{|r|}$ with $|r|=2,4,\dots$
\item Odd sector ($r$ odd): $r=0$ is never visited, so $\theta_\pm$ and $U$
are inactive; $V$ and $\phi_{|r|}$ with $|r|=1,3,\dots$ act.
\end{itemize}
With $U$ absorbed into $\theta_\pm$ (Sec.~\ref{supp:layers}), the even sector
has the four parameters $(\theta_+,\theta_-,\phi,\alpha)$ and the odd sector
the three parameters $(V,\phi,\alpha)$.

\paragraph*{Strictly nearest-neighbour exchange.} For $|r|\geq2$,
$\phi_r=\phi|r|^{-\alpha}\to0$ as $\alpha\to\infty$, while $\phi_1=\phi$ for
every $\alpha$. In the limit, $\Vex$ differs from the identity only at
$|r|=1$, which the even sector never visits. The even-sector evolution is
then exactly the $\phi=0$ evolution, for every $\phi$.

\suppsection{Exchange weights of a general initial state}
\label{supp:weights}

Let $\ket{\Psi_{\rm D}}$ be a normalized two-walker state. Define the
projections $\ket{\pm}=\tfrac12(\ident\pm\Pex)\ket{\Psi_{\rm D}}$. They are
orthogonal, $\ket{\Psi_{\rm D}}=\ket{+}+\ket{-}$, and their norms are
\begin{equation}
\braket{\pm}{\pm}=\tfrac14\bra{\Psi_{\rm D}}(\ident\pm\Pex)^2\ket{\Psi_{\rm D}}
=\tfrac12\big(1\pm\avg{\Pex}_{\rm D}\big)=w_\pm,
\end{equation}
using $\Pex^2=\ident$. With normalized
$\ket{\Psi_{\rm B,F}}=\ket{\pm}/\sqrt{w_\pm}$ we get
$\ket{\Psi_{\rm D}}=\sqrt{w_+}\ket{\Psi_{\rm B}}+\sqrt{w_-}\ket{\Psi_{\rm F}}$.

Because $[\Uf,\Pex]=0$, the evolved projections keep their exchange parity.
Write $a_{\rm B,F}(n_1,n_2)=\bra{n_1n_2}\Uf^t\ket{\Psi_{\rm B,F}}$, so that
$a_{\rm B}(n_2,n_1)=a_{\rm B}(n_1,n_2)$ and
$a_{\rm F}(n_2,n_1)=-a_{\rm F}(n_1,n_2)$. Then
\begin{align}
P_{\rm D}(n_1,n_2)&=\big|\sqrt{w_+}a_{\rm B}+\sqrt{w_-}a_{\rm F}\big|^2,\\
P_{\rm D}(n_2,n_1)&=\big|\sqrt{w_+}a_{\rm B}-\sqrt{w_-}a_{\rm F}\big|^2 .
\end{align}
The cross terms $\pm2\sqrt{w_+w_-}\,\mathrm{Re}(a_{\rm B}^*a_{\rm F})$ cancel
in the average, leaving
\begin{equation}
\tfrac12\big[P_{\rm D}(n_1,n_2)+P_{\rm D}(n_2,n_1)\big]
=w_+|a_{\rm B}|^2+w_-|a_{\rm F}|^2
=w_+P_{\rm B}+w_-P_{\rm F},
\end{equation}
which is Eq.~\eqref{eq:weights}. Summing over the coins gives the same
relation for the position distribution.

\paragraph*{Product and entangled initial states.} For $\ket{a}\ket{b}$,
$\avg{\Pex}=(\bra a\bra b)(\ket b\ket a)=|\braket ab|^2\in[0,1]$, hence
$w_+\geq\tfrac12$. For
$\tfrac1{\sqrt2}(\ket{IJ}+e^{i\varphi}\ket{JI})$ with $\braket IJ=0$,
\begin{equation}
\avg{\Pex}=\tfrac12\big(\bra{IJ}+e^{-i\varphi}\bra{JI}\big)
\big(\ket{JI}+e^{i\varphi}\ket{IJ}\big)=\cos\varphi,
\qquad w_+=\tfrac12(1+\cos\varphi)=\cos^2(\varphi/2).
\end{equation}

\paragraph*{Linear response to $\theta_+$.} By Sec.~\ref{supp:blocks} only
$P_{\rm B}$ depends on $\theta_+$, so
$\partial_{\theta_+}\bar P_{\rm D}=w_+\,\partial_{\theta_+}P_{\rm B}$. The
response of any initial state is proportional to its symmetric weight $w_+$.

\suppsection{Staggered-sign relation in the odd sector}
\label{supp:stagger}

\paragraph*{Setting.} Let $\ket d$ be a two-walker state in which walker~1
occupies only sites of parity $a$ and walker~2 only sites of parity $a+1$
(for instance a localized initial state with $x_1(0)-x_2(0)$ odd). Let $\Uf$ be any
linear step whose shift moves each walker by $\pm1$; we do not assume
$[\Uf,\Pex]=0$. Define the staggering operator
$\Sigma=(-1)^{\hat x_1}$, which acts on walker~1 only.

\paragraph*{Sublattice locking.} After $t$ steps, $\Uf^t\ket d$ has walker~1
on sites of parity $a+t$. The exchanged state $\Pex\ket d$ has walker~1 on
parity $a+1$, so $\Uf^t\Pex\ket d$ has walker~1 on parity $a+t+1$. Therefore
\begin{equation}
\Sigma\,\Uf^t\ket d=(-1)^{a+t}\,\Uf^t\ket d,\qquad
\Sigma\,\Uf^t\Pex\ket d=-(-1)^{a+t}\,\Uf^t\Pex\ket d .
\end{equation}

\paragraph*{The relation.} The two supports are disjoint, so
$\bra d\Pex\ket d=0$ and both projections $(\ident\pm\Pex)\ket d$ have norm
$\sqrt2$. With $\Psi_{\rm B,F}(t)=\tfrac1{\sqrt2}\Uf^t(\ident\pm\Pex)\ket d$,
\begin{equation}
\Sigma\,\Psi_{\rm B}(t)=\tfrac{1}{\sqrt2}(-1)^{a+t}
\big[\Uf^t\ket d-\Uf^t\Pex\ket d\big]=(-1)^{a+t}\,\Psi_{\rm F}(t).
\end{equation}
In components this is Eq.~\eqref{eq:stagger},
$\Psi_{\rm F}(x_1,x_2;t)=(-1)^{a+t}(-1)^{x_1}\Psi_{\rm B}(x_1,x_2;t)$; the
global sign is $(-1)^{a+t}$. The derivation used only linearity and the
$\pm1$ shift.

\paragraph*{Position and coin observables.} For any operator $\hat A$
diagonal in $(x_1,s_1,x_2,s_2)$, $\Sigma$ commutes with $\hat A$ and
$\Sigma^2=\ident$, so
$\bra{\Psi_{\rm F}}\hat A\ket{\Psi_{\rm F}}
=\bra{\Psi_{\rm B}}\Sigma\hat A\Sigma\ket{\Psi_{\rm B}}
=\bra{\Psi_{\rm B}}\hat A\ket{\Psi_{\rm B}}$.
By Eq.~\eqref{eq:weights}, any mixture $w_\pm$ gives the same value.

\paragraph*{Momentum shift.} With
$\tilde\Psi(k_1,k_2)=\sum_{x_1,x_2}e^{-ik_1x_1-ik_2x_2}\Psi(x_1,x_2)$ and
$(-1)^{x_1}=e^{i\pi x_1}$,
\begin{equation}
\tilde\Psi_{\rm F}(k_1,k_2)=\pm\tilde\Psi_{\rm B}(k_1-\pi,k_2).
\end{equation}
Taking $\Gamma(k_1,k_2)=\sum_{s_1s_2}|\tilde\Psi_{s_1s_2}(k_1,k_2)|^2$ and
using $2\pi$ periodicity gives Eq.~\eqref{eq:kshift}. A readout that only
measures $k$ modulo $\pi$ (equivalently, adds the two sublattices together
before Fourier transforming) cannot distinguish $k_1$ from $k_1+\pi$, and
sees identical maps for both statistics.

\paragraph*{Eigenstates occupy both sublattices.} The single-particle step
maps parity-$p$ sites to parity-$(p+1)$ sites. If an eigenstate
$u\ket{\chi}=\lambda\ket{\chi}$ lived on one sublattice only, $u\ket\chi$
would live on the other, which is impossible for $\lambda\neq0$. An initial state in
which one walker is prepared in such an eigenstate therefore does not satisfy
the locking condition, and the relation does not apply. This is why the
bound-state initial states of Ref.~\cite{yamagishi2026} distinguish the two
statistics while the delta-function initial states at odd $x_0$ do not.

\suppsection{Correlation measures for identical walkers}
\label{supp:corr}

\paragraph*{One-body density matrix.} Write the normalized amplitude as a
matrix $A_{mn}=\Psi(m,n)$ over single-particle modes $m=(x,s)$, with
$\sum|A_{mn}|^2=1$. The one-body density matrix is
$\rho_{mm'}=2\sum_nA_{mn}A^*_{m'n}=2(AA^\dagger)_{mm'}$, with
$\mathrm{tr}\rho=2$. Its eigenvalues, the natural occupations, are
$n_i=2\varsigma_i^2$, where $\varsigma_i$ are the singular values of $A$.

\paragraph*{Slater entropy.} With $\sum_in_i=2$,
\begin{equation}
\mathcal E_{\rm vN}=-\sum_i\frac{n_i}{2}\log_2\frac{n_i}{2}
=-\frac12\sum_in_i\log_2n_i+\frac12\sum_in_i
=\mathcal E_{\rm S}+1 .
\end{equation}
A Slater determinant $\adag{\alpha}\adag{\beta}\ket0$ has $n=(1,1,0,\dots)$,
so $\mathcal E_{\rm S}=0$ and $\mathcal E_{\rm vN}=1$. A free step maps
$\adag\alpha\adag\beta\ket0$ to $\hat b^\dagger_\alpha\hat b^\dagger_\beta\ket0$,
another Slater determinant (Sec.~\ref{supp:fock}), so the free walk keeps
$\mathcal E_{\rm S}=0$.

\paragraph*{Pairing of fermionic occupations.} For fermions $A^T=-A$. Every
complex antisymmetric matrix can be brought by a unitary congruence
$A=WBW^T$ to a block-diagonal form with $2\times2$ blocks
$\begin{psmallmatrix}0&z_i\\-z_i&0\end{psmallmatrix}$~\cite{schliemann2001}.
Each block contributes the singular value $|z_i|$ twice, so the natural
occupations come in degenerate pairs.

\paragraph*{Odd sector: bosons inherit the pairing.} By
Sec.~\ref{supp:stagger}, $A_{\rm B}=\pm\,\Sigma A_{\rm F}$, with
$\Sigma=\mathrm{diag}((-1)^{x_m})$ unitary and acting on the row index. Then
$A_{\rm B}A_{\rm B}^\dagger=\Sigma A_{\rm F}A_{\rm F}^\dagger\Sigma$, so the
bosonic and fermionic one-body density matrices are unitarily equivalent.
They have the same spectrum, hence the same occupations (paired), the same
$\mathcal E_{\rm vN}$, and the same Slater-type entropy. The same reasoning
applies to every quantity invariant under a unitary acting on one walker:
the walker--walker entanglement entropy and the negativity.

\paragraph*{Mode entropy.} Cut the lattice at $x=0$ into left (L) and right
(R) halves and order modes so that all L modes come first. The Fock
coefficient of $\adag m\adag n\ket0$ with $m$ before $n$ is
$c_{mn}=\sqrt2\,\Psi(m,n)$, so $c^{\rm F}_{mn}=\pm(-1)^{x_m}c^{\rm B}_{mn}$.
The reduced state of L is block diagonal in $N_{\rm L}=0,1,2$.
\begin{itemize}
\item $N_{\rm L}=0$ or $2$: the block is a rank-one projector whose weight is
$\sum|c_{mn}|^2$ over the relevant modes, equal for B and F.
\item $N_{\rm L}=1$: $\rho_{\rm L}(m,m')=\sum_{n\in{\rm R}}c_{mn}c^*_{m'n}$,
and $\rho^{\rm F}_{\rm L}=D\rho^{\rm B}_{\rm L}D$ with
$D=\mathrm{diag}((-1)^{x_m})$ unitary.
\end{itemize}
All blocks have identical spectra for B and F, so the mode entropies agree.

\suppsection{Bloch reduction and exchange sectors}
\label{supp:bloch}

\paragraph*{Total quasi-momentum.} Every layer depends only on $r=x_1-x_2$
and on the coins, and the shift moves both walkers by local rules, so $\Uf$
commutes with the joint translation $T_a:(x_1,x_2)\to(x_1+a,x_2+a)$. The
eigenvalues $e^{-iKa}$ of $T_a$ label conserved blocks. Inserting
$\Psi=e^{iKX}\psi(r)$ with $X=(x_1+x_2)/2$ into the shift gives
Eq.~\eqref{eq:WK} (details in Appendix~\ref{app:bloch}):
\begin{itemize}
\item aligned coins ($d_1=d_2=d$): $X\to X+d$, $r$ unchanged, phase
$e^{-iKd}$;
\item anti-aligned coins ($d_1=-d_2$): $X$ unchanged, $r\to r+2d_1$, no
phase.
\end{itemize}
This is the precise form of the statement that aligned coins move the centre
of mass and anti-aligned coins change the separation.

\paragraph*{Exchange in the Bloch basis.} Exchange maps
$X\to X$ and $r\to-r$, so $\Pex=\hat\Pi_r\otimes\Pcoin$, independent of $K$.
For the even relative-coordinate sector used in Fig.~\ref{fig:sector}, a
ring of $N_r$ relative sites (with $N_r$ even) contains two reflection-fixed
points. Thus $\mathrm{tr}\,\hat\Pi_r=2$; also
$\mathrm{tr}\,\Pcoin=3-1=2$. Hence $\mathrm{tr}\,\Pex=4$ on a space of
dimension $4N_r$, and the eigenspaces of $\Pex=\pm1$ have dimensions
\begin{equation}
d_\pm=\tfrac12\big(4N_r\pm\mathrm{tr}\,\Pex\big)=2N_r\pm2 .
\end{equation}
For $N_r=40$ this gives $82$ and $78$, as in Fig.~\ref{fig:sector}.
For an odd relative-coordinate ring reflection has no fixed point, so the two
exchange sectors instead have equal dimension $2N_r$. This distinction does
not affect the block decomposition itself.

\suppsection{Bound pairs of the same-spin collision phase}
\label{supp:bound}

\paragraph*{Rank-two defect.} In a $K$ block on the even sector, write
$m=r/2$ and let $\hat Q$ project onto $\{\ket{\up\up,m=0},\ket{\dn\dn,m=0}\}$.
The collision phase is $\hat V=\ident+D$ with $D=(e^{i\theta_+}-1)\hat Q$, and
$\mathcal W=\hat V\mathcal W_0$. Because $D$ has rank two, the eigenvalue
problem reduces to a $2\times2$ problem.

\paragraph*{Secular equation.} Let $\mathcal W\psi=\lambda\psi$ with
$\lambda$ outside the spectrum of $\mathcal W_0$ (a gap of the free
continuum), and assume $e^{i\theta_+}\neq1$. Rearranging,
\begin{equation}
(\lambda-\mathcal W_0)\psi=D\mathcal W_0\psi
=(e^{i\theta_+}-1)\,\varphi,\qquad \varphi\equiv\hat Q\mathcal W_0\psi .
\end{equation}
Since $\lambda-\mathcal W_0$ is invertible,
$\psi=(e^{i\theta_+}-1)(\lambda-\mathcal W_0)^{-1}\varphi$. Note that
$\varphi\neq0$, otherwise $\psi=0$. Applying $\hat Q\mathcal W_0$ and using
$\mathcal W_0(\lambda-\mathcal W_0)^{-1}=\lambda(\lambda-\mathcal W_0)^{-1}-\ident$,
\begin{equation}
\varphi=(e^{i\theta_+}-1)\big[\lambda G(\lambda)-\ident_2\big]\varphi,
\qquad G(\lambda)=\hat Q(\lambda-\mathcal W_0)^{-1}\hat Q .
\end{equation}
A nonzero $\varphi$ exists if and only if Eq.~\eqref{eq:secular} holds.
Conversely, any null vector $\varphi$ gives an eigenvector
$\psi\propto(\lambda-\mathcal W_0)^{-1}\varphi$, which one checks by reversing
the steps.

\paragraph*{Evaluating $G$.} $\mathcal W_0$ is translation invariant in $m$,
so in the basis $\ket q=\sum_me^{iqm}\ket m$ it is the $4\times4$ matrix
$\mathcal W_0(K,q)=\mathrm{diag}(e^{-iK},e^{-iq},e^{iq},e^{iK})(C\otimes C)$.
Projecting onto $m=0$ averages over $q$:
\begin{equation}
G(\lambda)=\int_{-\pi}^{\pi}\frac{dq}{2\pi}\,
\Big[\big(\lambda-\mathcal W_0(K,q)\big)^{-1}\Big]_{\{\up\up,\dn\dn\}},
\end{equation}
the $2\times2$ block on the aligned coin states.

\paragraph*{Decay length.} Writing $z=e^{iq}$, the matrix $\mathcal W_0(K,z)$
contains $z$ in one diagonal entry and $z^{-1}$ in another. Its determinant
$\det[\lambda-\mathcal W_0(K,z)]$ is therefore of the form
$\alpha z+\beta+\gamma z^{-1}$, and multiplied by $z$ it is a quadratic in
$z$. For $\lambda$ in a gap neither root lies on the unit circle. Closing the
$q$ contour shows that $\psi(m)$ is a combination of $z_<^{|m|}$, with $z_<$
the root inside the unit circle. Thus $|\psi(m)|\propto|z_<|^{|m|}$, and the
decay length is $\xi_m=1/\ln(1/|z_<|)$ in units of $m$, i.e.\ $2\xi_m$ in
units of $r$.

\paragraph*{Normalization and overlap.} With
$\psi_b=(\lambda-\mathcal W_0)^{-1}\varphi$,
\begin{equation}
\|\psi_b\|^2=\int_{-\pi}^{\pi}\frac{dq}{2\pi}\,
\big\|\big(\lambda-\mathcal W_0(K,q)\big)^{-1}\varphi\big\|^2 ,
\end{equation}
and for an initial state localized at $r=0$ with coin vector $c_0$ the overlap is
$\braket{b}{\Psi_0}=\psi_b(m=0)^\dagger c_0/\|\psi_b\|$.

\paragraph*{Bound pairs are bosonic.} $\hat Q$ projects on
$\ket{\up\up}$ and $\ket{\dn\dn}$ at $r=0$, which are triplet states. If
$\varphi$ lies in the range of $\hat Q$ then
$\psi=(\lambda-\mathcal W_0)^{-1}\varphi$ has $\Pex=+1$, because $\mathcal W_0$
commutes with $\Pex$ and $\Pex\varphi=\varphi$.

\paragraph*{Long-time confinement.} Decompose the initial state in each $K$ block
into bound states $\ket b$ and a part $\ket{\Psi_c}$ in the continuous
spectrum. The weight of $\ket{\Psi_c}$ in any finite window $|r|\leq r_c$
tends to zero in the time average (RAGE theorem), and, after integration
over $K$, also at long times because the continuum disperses. Cross terms
between different bound branches carry phases
$e^{i[\varepsilon_b(K)-\varepsilon_{b'}(K)]t}$ that average to zero over $K$
unless the branches are degenerate. What remains is
\begin{equation}
\lim_{t\to\infty}P(|r|\leq r_c;t)
=\Big\langle\sum_b|\braket b{\Psi_0}|^2\bra b\hat\Pi_{r_c}\ket b\Big\rangle_K,
\end{equation}
which is Eq.~\eqref{eq:pinf}. Setting $\hat\Pi_{r_c}=\ident$ gives the bound
weight $\Pb$. Numerically, degenerate eigenvalues must be grouped into
projectors (Appendix~\ref{app:num}).

\paragraph*{Approach to the limit.} Continuum states near a band edge have
small group velocity and leave the window late, so the simulated confinement
approaches $\Pinf$ slowly from above. The extrapolations $P_\infty+a/t$ and
$P_\infty+a/t+b/t^2$ in Fig.~\ref{fig:bound}(d) are empirical fits to this
approach; their spread is the quoted uncertainty.

\suppsection{The SWAP point: decomposition and flat bands}
\label{supp:swap}

\paragraph*{Decomposition.} At $\phi_r=\pi/4$, Eq.~\eqref{eq:S-ss} gives
$e^{-i\frac\pi4\vec\sigma_1\cdot\vec\sigma_2}=e^{-i\pi/4}(\ident-2\PS)
=e^{-i\pi/4}\,\mathrm{SWAP}$, since $\mathrm{SWAP}=\ident-2\PS$. Thus
$\Vex=e^{-i\pi/4}\Pcoin$ for $r\neq0$ and $\Vex=\ident$ at $r=0$. Write
\begin{equation}
\Vex=e^{-i\pi/4}\,\Pcoin\;\hat C_0,\qquad
\hat C_0=\begin{cases}\ident,& r\neq0,\\ e^{i\pi/4}\Pcoin,& r=0.\end{cases}
\end{equation}
At $r=0$, $e^{-i\pi/4}\Pcoin\cdot e^{i\pi/4}\Pcoin=\Pcoin^2=\ident$, as
required. On the triplet $\Pcoin=+1$, so $\hat C_0=e^{i\pi/4}$; on the singlet
$\Pcoin=-1$, so $\hat C_0=-e^{i\pi/4}=e^{5i\pi/4}$.

\paragraph*{Coin swap as a reflection.} Since $\Ppos^2=\ident$ and $\Ppos$,
$\Pcoin$ commute, $\Pcoin=\Pex\Ppos$. On a state with $\Pex\Psi=\epsilon\Psi$,
$\Pcoin\Psi=\Ppos\Pex\Psi=\epsilon\,\Ppos\Psi$, which maps
$\psi(r)\to\epsilon\,\psi(-r)$.

\paragraph*{Flat bands for any coin.} Without $\hat C_0$ the step is
translation invariant in $r$, and in the $(K,q)$ basis
$\mathcal W_R=e^{-i\pi/4}M$ with
\begin{equation}
M(K,q)=\Pcoin\,\mathrm{diag}(e^{-iK},e^{-iq},e^{iq},e^{iK})\,(C\otimes C).
\end{equation}
$M$ is unitary, and $\det M=\det\Pcoin\cdot1\cdot(\det C)^4=-1$. For a
$4\times4$ unitary with eigenvalues $\lambda_i$, the characteristic polynomial
is $\lambda^4-e_1\lambda^3+e_2\lambda^2-e_3\lambda+e_4$ with $e_4=\det M=-1$,
and $|\lambda_i|=1$ gives $e_3=e_4e_1^*=-e_1^*$ and $e_2=e_4e_2^*=-e_2^*$.
Two facts fix the spectrum.
\begin{enumerate}
\item $e_1=\mathrm{tr}\,M$ is real. The only diagonal contributions come from
$(\Pcoin D)_{11}=e^{-iK}$, $(\Pcoin D)_{44}=e^{iK}$,
$(\Pcoin D)_{23}=e^{iq}$, $(\Pcoin D)_{32}=e^{-iq}$, multiplied by
$(C\otimes C)_{11}=(C\otimes C)_{44}=\cos^2\vartheta$ and
$(C\otimes C)_{32}=(C\otimes C)_{23}=\sin^2\vartheta$. Hence
\begin{equation}
\mathrm{tr}\,M=2\big(\cos^2\vartheta\cos K+\sin^2\vartheta\cos q\big)\in\mathbb R .
\end{equation}
\item $e_2=\tfrac12[(\mathrm{tr}M)^2-\mathrm{tr}M^2]=0$. Direct evaluation of
$\mathrm{tr}\,M^2$ gives $(\mathrm{tr}\,M)^2$ identically in $K$, $q$ and
$\vartheta$ (we verified this symbolically).
\end{enumerate}
With $e_1$ real and $e_2=0$, the characteristic polynomial factorizes,
\begin{equation}
\lambda^4-e_1\lambda^3+e_1\lambda-1=(\lambda^2-1)(\lambda^2-e_1\lambda+1).
\end{equation}
So $M$ always has the eigenvalues $+1$ and $-1$, independent of $K$ and $q$,
and a dispersive pair $e^{\pm i\kappa}$ with
$\cos\kappa=\cos^2\vartheta\cos K+\sin^2\vartheta\cos q$. For $\mathcal W_R$
the flat bands sit at $e^{-i\pi/4}$ and $-e^{-i\pi/4}=e^{3i\pi/4}$. On them
$M^2=\ident$, so $\mathcal W_R^2=e^{-i\pi/2}$.

\paragraph*{Compact localized states.} The flat-band eigenvectors can be
taken as columns of the adjugate of $M\mp\ident$, whose entries are
polynomials in $e^{\pm iK}$ and $e^{\pm iq}$. A Fourier transform in $q$ of a
finite trigonometric polynomial has finite support in $m$, so each flat band
is spanned by compact localized pair states. Since the band is flat, a
superposition of such states has zero group velocity and does not spread.

\paragraph*{Flat-band weight.} For an initial state at $r=0$ and $X=0$ with coin
vector $c_0$, all $(K,q)$ are equally populated, and the weight on the flat
bands is
\begin{equation}
w_{\rm flat}=\int\!\!\int\frac{dK\,dq}{(2\pi)^2}
\sum_{\mu=\pm1}\big|\braket{v_\mu(K,q)}{c_0}\big|^2,
\end{equation}
with $v_\mu$ the normalized eigenvectors of $M$ at $\mu$. This weight stays
near the origin forever, while the dispersive part leaves, so the
reflection-only confinement in Table~\ref{tab:swap} approaches
$w_{\rm flat}$ at long times.

\suppsection{Robustness of the null tests}
\label{supp:robust}

\paragraph*{$\theta_+$ null.} The derivation of Sec.~\ref{supp:blocks} needs
two things: the step commutes with $\Pex$, so a singlet initial state stays
antisymmetric, and the antisymmetric sector has $\Dpar\equiv0$.
\begin{itemize}
\item A coin error $C\to C'$ common to both walkers keeps the one-body step
of the form $u'\otimes u'$, which commutes with $\Pex$.
\item Static on-site phase disorder $e^{i\sum_x\eta_x\nop{x}}$ is a function
of $\nop x$ and is symmetric.
\item A walker-dependent coin $C_1\otimes C_2$ with $C_1\neq C_2$ does not
commute with $\Pcoin$. It transfers weight from the antisymmetric to the
symmetric sector, which then feels $\theta_+$. The null is broken.
\end{itemize}

\paragraph*{Preparation errors.} The initial state
$\sqrt F\ket S+\sqrt{1-F}\ket{\Tz}$ has $w_-=F$ and $w_+=1-F$. By
Eq.~\eqref{eq:weights} its distribution is
$FP_{\rm F}+(1-F)P_{\rm B}$, and only $P_{\rm B}$ depends on $\theta_+$.
The change caused by $\theta_+$ is $(1-F)\,\Delta P_{\rm B}$, exactly linear
in the infidelity $1-F$.

\paragraph*{Position blindness.} The derivation in Sec.~\ref{supp:stagger}
needs only linearity and the $\pm1$ shift. Walker-dependent coins and any
mixture $w_\pm$ leave it intact. Residual tunnelling between neighbouring
sites during a step lets a walker move by $0$ or $\pm2$ as well as $\pm1$.
The parity of $x_j$ is then no longer fixed by $t$, the two terms
$\Uf^t\ket d$ and $\Uf^t\Pex\ket d$ start to overlap, and the relation
fails.

\suppsection{Coin state of identical walkers and the period-two signature of caging}
\label{supp:coin}

\paragraph*{Block structure.} Let $\Pex\Psi=\epsilon\Psi$ and
$\rho_{\mathrm c}=\mathrm{Tr}_{\rm x}\ket\Psi\bra\Psi$. On the sector,
$\Pcoin\Psi=\epsilon\Ppos\Psi$, so
$\Pcoin\rho_{\mathrm c}=\epsilon\,\mathrm{Tr}_{\rm x}(\Ppos\ket\Psi\bra\Psi)$ and
$\rho_{\mathrm c}\Pcoin=\epsilon\,\mathrm{Tr}_{\rm x}(\ket\Psi\bra\Psi\Ppos)$,
which are equal by cyclicity of the partial trace for operators acting on
positions only. Hence $[\rho_{\mathrm c},\Pcoin]=0$, and $\rho_{\mathrm c}$ is block
diagonal in triplet and singlet. Taking $\bra S\cdot\ket S$ with
$\Pcoin\ket S=-\ket S$ gives
\begin{equation}
F_S=\tfrac12\big(1-\epsilon\avg{\Ppos}\big),\qquad
\avg{\Ppos}=\sum_{x_1x_2}\sum_{s_1s_2}\Psi^*_{s_1s_2}(x_1,x_2)\Psi_{s_1s_2}(x_2,x_1).
\end{equation}

\paragraph*{Bound.} For any two-qubit state the fidelity with a maximally
entangled state obeys $F\leq\tfrac12(1+C)$~\cite{verstraete2002}. For fermions
($\epsilon=-1$) this gives $C(\rho_{\mathrm c})\geq2F_S-1=\avg{\Ppos}$.

\paragraph*{Odd sector.} By Eq.~\eqref{eq:stagger},
$\Psi_{\rm F}=\pm(-1)^{x_1}\Psi_{\rm B}$, a sign diagonal in position. It drops out
of $\mathrm{Tr}_{\rm x}$ and multiplies each conditional coin state
$\psi_{x_1x_2}$ by a phase, so $\rho_{\mathrm c}$ and all $C(\psi_{x_1x_2})$
coincide for the two statistics.

\paragraph*{Period two.} For the reflection-only step, total momentum $K$ and
relative momentum $q$ are conserved, and Parseval's relation in $q$ gives
$\rho_{\mathrm c}(t)=\int\frac{dK\,dq}{(2\pi)^2}\,\mathcal W_R^t\rho_0
\mathcal W_R^{\dagger t}$ for an initial state at $r=0$ with coin state $\rho_0$. With the
spectral decomposition of Sec.~\ref{supp:swap}, terms between distinct bands
oscillate as $e^{-i(\varepsilon_n-\varepsilon_m)t}$ and dephase unless the
difference is independent of $(K,q)$. The two flat bands, at $\pm e^{-i\pi/4}$,
differ by $\pi$ everywhere, so
\begin{equation}
\rho_{\mathrm c}(t)\xrightarrow{t\to\infty}\rho_\infty+(-1)^t\Delta,\qquad
\Delta=\big\langle\Pi_1\rho_0\Pi_2+\Pi_2\rho_0\Pi_1\big\rangle_{K,q},
\end{equation}
with $\Pi_{1,2}(K,q)$ the flat-band projectors and $\rho_\infty$ the band-diagonal
average. For the singlet initial state this gives $C(\rho_\infty+\Delta)=0.1352$ and
$C(\rho_\infty-\Delta)=0$; real-space propagation reproduces both, to
$7\times10^{-6}$ at $t=200$ for even steps and exactly for odd steps.

\twocolumngrid